\documentclass[a4paper,fleqn]{cas-sc}

\usepackage{placeins}
\usepackage{xcolor}
\usepackage[authoryear]{natbib}
 \usepackage{adjustbox}
 \usepackage{threeparttable} 
 \usepackage{tabularx}
 \newcolumntype{Y}{>{\centering\arraybackslash}X}
 \usepackage{subcaption}
\usepackage{algorithm}
\usepackage{algpseudocode}
\usepackage{amsthm}
\usepackage{booktabs}
\usepackage{xcolor}
\usepackage{colortbl}
\usepackage{makecell}
\usepackage{amssymb}
\usepackage{graphicx}
\usepackage{pifont} 

\usepackage{longtable}
\usepackage{multirow}
\usepackage{booktabs}

\usepackage{tikz} \newcommand{\cmark}{\tikz[baseline=-0.35ex,x=0.65em,y=0.65em]{\draw[line width=0.6pt,line cap=round,line join=round] (0,0.55) -- (0.28,0) -- (0.9,1.35);}}

\definecolor{grayRow}{rgb}{0.92,0.92,0.92}
\newtheorem{proposition}{Proposition}
\newtheorem{theorem}{Theorem}

\def\tsc#1{\csdef{#1}{\textsc{\lowercase{#1}}\xspace}}
\tsc{WGM}
\tsc{QE}
\tsc{EP}
\tsc{PMS}
\tsc{BEC}
\tsc{DE}

\newcommand{\UseBodyFontInFloats}{\let\sfdefault\rmdefault\let\sffamily\rmfamily\rmfamily} \AddToHook{env/table/begin}{\UseBodyFontInFloats} \AddToHook{env/table*/begin}{\UseBodyFontInFloats} \AddToHook{env/figure/begin}{\UseBodyFontInFloats} \AddToHook{env/figure*/begin}{\UseBodyFontInFloats} \AddToHook{env/longtable/begin}{\UseBodyFontInFloats} \AddToHook{env/tabular/begin}{\UseBodyFontInFloats} \AddToHook{env/tabular*/begin}{\UseBodyFontInFloats} \AddToHook{env/tabularx/begin}{\UseBodyFontInFloats} \begin{document}
\let\WriteBookmarks\relax
\def\floatpagepagefraction{1}
\def\textpagefraction{.001}
\shorttitle{Variable Platooning for Modular Autonomous Vehicles in Last-Mile Logistics}
\shortauthors{Yang et~al.}

\title [mode = title]{Variable Platooning for Modular Autonomous Vehicles in Last-Mile Logistics}

\author[label1,label2]{Rongchao Yang}
\author[label1,label2]{Peng Sun}
\author[label3]{W. Y. Szeto}
\author[label1,label2]{Junfang Tian}\cormark[1]
\author[label4]{Rui Jiang}

\affiliation[label1]{organization={Institute of Systems Engineering, College of Management and Economics, Tianjin University},
 addressline={No. 92 Weijin Road},
 city={Nankai District},
 postcode={300072},
 state={Tianjin},
 country={China}}
\affiliation[label2]{organization={Laboratory of Computation and Analytics of Complex Management Systems (CACMS), Tianjin University},
 addressline={No. 92 Weijin Road},
 city={Nankai District},
 postcode={300072},
 state={Tianjin},
 country={China}}
 \affiliation[label3]{organization={Department of Civil Engineering, The University of Hong Kong},
 addressline={Pokfulam Road},
 state={Hong Kong},
 country={China}}
\affiliation[label4]{organization={School of Systems Science, Beijing Jiaotong University},
addressline={No. 3 Shangyuancun},
city={Haidian District},
postcode={100044},
state={Beijing},
country={China}}

\credit{Conceptualization of this study, Methodology, Software}

\cortext[cor1]{Corresponding author: \href{mailto:jftian@tju.edu.cn}{jftian@tju.edu.cn}}

\begin{abstract}
Modular autonomous vehicles (MAVs), characterized by their flexible platooning capabilities, offer a promising solution for improving operational efficiency in urban last-mile logistics. This study investigates the modular autonomous vehicle variable platooning problem (MAVVPP). A mixed-integer linear programming (MILP) model is formulated to minimize the total energy cost. To solve this problem, an enhanced Benders decomposition algorithm is proposed, incorporating several problem-specific inequalities and strengthened feasibility cuts to accelerate convergence. For large-scale instances, a platooning-enhanced adaptive large neighborhood search (ALNS) algorithm is designed, with tailored initial solution generation and platoon-oriented destroy and repair operators. Numerical experiments demonstrate that the enhanced Benders algorithm obtains feasible solutions for all 84 tested small- and medium-scale instances and solves 70 of them to optimality. The ALNS provides solutions close to the Benders benchmarks at substantially shorter computation times and exhibits consistent solution quality on instances with up to 160 customers. A sensitivity analysis reveals that platooning benefits depend on both the energy-saving coefficient and the spatial distribution of customers. At a platooning saving coefficient of 0.2, reductions in total energy cost relative to the solo-driving baseline range from 5.63\% to 17.09\% across the 18 instances. Relative savings are greatest for clustered instances and do not increase consistently with the number of customers. These findings support the energy-saving potential of MAV platooning and highlight the importance of considering customer spatial characteristics when evaluating its operational value.
\end{abstract}


\renewcommand{\printorcid}{}
\maketitle

\section{Introduction}

Rapid urbanization and the exponential growth of e-commerce have driven a dramatic surge in global logistics demand over the past decade, particularly in last-mile operations (\citealp{Zhao2025105031}, \citealp{Voigt2025477491}). Notably, last-mile delivery remains one of the most cost-intensive phases of logistics operations, accounting for 53\% of total shipping costs in 2023, compared with 41\% in 2018 (\citealp{WEF2024UrbanLogistics}). Unlike traditional logistics models characterized by single-point delivery, the last mile process has undergone a paradigm shift toward a high-frequency, low-volume distribution, with service nodes becoming increasingly geographically dispersed and fragmented (\citealp{Savelsbergh2016579590}). This transformation has substantially increased the operational complexity of urban logistics systems.

Merchandise returns also generate a reverse flow of goods from customers to retailers. In the United States, the value of merchandise returns was projected to reach US\$890 billion in 2024, equivalent to 16.9\% of annual retail sales \citep{NRFHappyReturns2024}. In last-mile operations, a vehicle may deliver goods to a customer and collect returned items during the same visit, giving rise to simultaneous pickup and delivery requirements (\citealp{Zhang2025147174}, \citealp{Li2022261291}). Meanwhile, logistics networks are undergoing a transition from single-center structures to multi-depot systems, a shift that is aimed at ensuring comprehensive service coverage in megacities (\citealp{Montoya-Torres2015115129}, \citealp{Zhang2022120}). Moreover, customers increasingly expect service within narrow time windows, imposing additional scheduling constraints on delivery operations. Taken together, these trends expose a fundamental mismatch between emerging last-mile service requirements and traditional fixed-capacity truck fleets, whose limited adaptability makes them ill-suited to the non-monotonic load dynamics induced by simultaneous pickup and delivery operations.

\begin{figure}[pos=!htbp]
    \centering
    \begin{subfigure}[b]{0.32\textwidth}
        \centering
        \includegraphics[width=\textwidth]{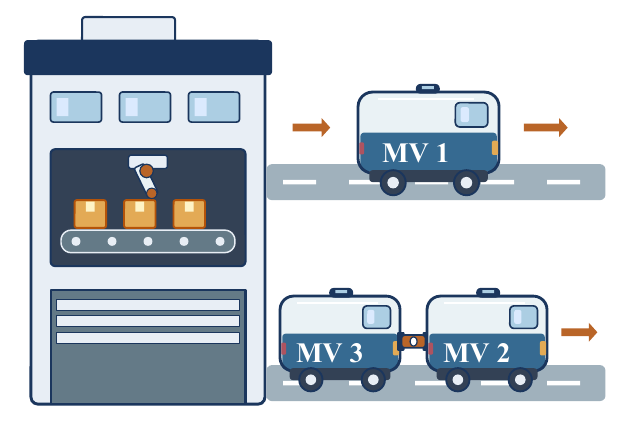}
        \caption{Dispatch from automated facilities.}
        \label{visual1_dispatch}
    \end{subfigure}
    \begin{subfigure}[b]{0.32\textwidth}
        \centering
        \includegraphics[width=\textwidth]{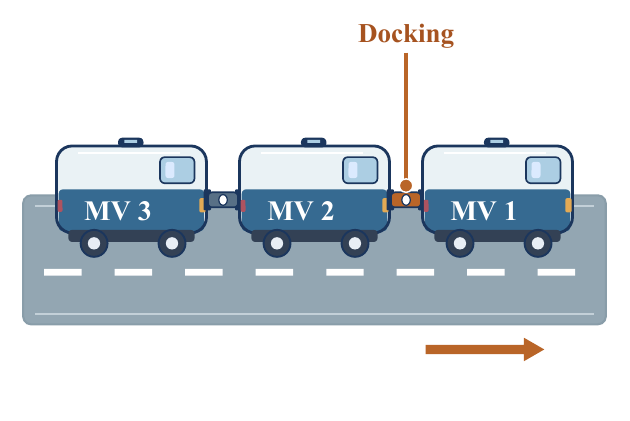}
        \caption{En-route platooning.}
        \label{visual2_platooning}
    \end{subfigure}
    \begin{subfigure}[b]{0.32\textwidth}
        \centering
        \includegraphics[width=\textwidth]{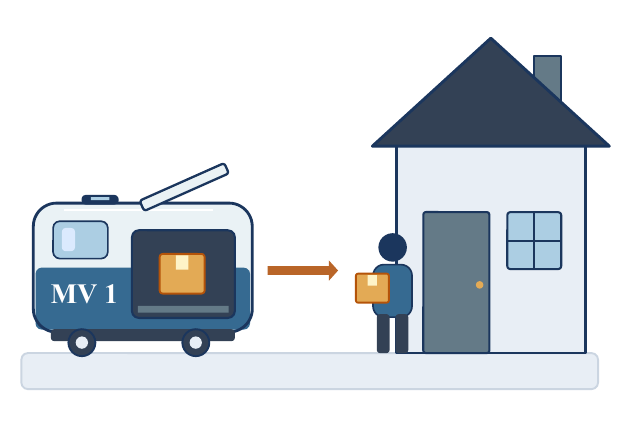}
        \caption{Independent last-mile delivery.}
        \label{visual3_delivery}
    \end{subfigure}
    
    \caption{Modular vehicle operations in last-mile logistics.}
    \label{The operational paradigm of modular vehicles: from facility dispatch to independent last-mile delivery.}
\end{figure}

In response to the limited adaptability of traditional fixed-capacity fleets, modular vehicles (MVs) have emerged as a promising technological alternative for urban logistics and have attracted growing attention from both academia and industry. Unlike traditional truck fleets or platooning systems coordinated solely through wireless communication, MVs possess unique physical linkage and separation capabilities (\citealp{Wang2025104251}). This capability endows the fleet with exceptional structural flexibility: MVs can dynamically reconfigure their formation in response to real-time traffic conditions and service demands. For example, multiple modules can dock to form a train-like platoon for energy conservation, or split at arbitrary nodes to execute independent delivery tasks along different paths (\citealp{Hatzenbuhler2023}). Inspired by the modular vehicle concept of \href{https://www.next-future-mobility.com/}{NEXT Future Transportation}, Figure~\ref{The operational paradigm of modular vehicles: from facility dispatch to independent last-mile delivery.} illustrates dispatch from automated facilities (Figure~\ref{visual1_dispatch}), en-route platooning (Figure~\ref{visual2_platooning}), and independent last-mile delivery (Figure~\ref{visual3_delivery}). By enabling such dynamic reconfiguration, MVs provide a promising operational basis for addressing the mismatch between bidirectional, time-constrained urban delivery demand and the rigid capacity structure of conventional fleets (\citealp{Lin2024925946}). In this context, extending the modular autonomous vehicle variable platooning problem to urban logistics settings with multiple depots, simultaneous pickup and delivery, and time windows constraints is both practically relevant and theoretically significant, as it requires the integrated consideration of routing, load dynamics, temporal coordination, and physical platoon reconfiguration. We refer to this problem as the modular autonomous vehicle variable platooning problem (MAVVPP).

Against this background, this study formulates the MAVVPP as a mixed integer linear programming (MILP) model. Recognizing that the problem structure naturally decomposes into strategic routing decisions and operational feasibility checks (capacity and time windows), we propose an enhanced Benders decomposition (BD) algorithm to solve the problem to optimality. This approach decomposes the intractable primal problem into a master problem (MP) and subproblems, accelerating convergence through the implementation of valid inequalities and specific acceleration strategies. To provide efficient decision support for the scheduling of MVs within large complex urban logistics networks, a platooning-enhanced adaptive large neighborhood search (ALNS) metaheuristic is also proposed. The main contributions of this paper are summarized as follows:
\begin{itemize}
    \item Firstly, we formulate a novel mathematical model to address the emerging complexities of modern urban logistics. We formally introduce the MAVVPP and develop a MILP model. This formulation captures the unique, dynamic en-route docking and splitting mechanisms of MVs, establishing a theoretical foundation for optimizing bidirectional urban logistics networks.
    \item Secondly, to overcome the computational intractability arising from the strong coupling between routing decisions and capacity variables, we propose an enhanced BD algorithm. To accelerate the slow convergence problems inherent in conventional BD, we develop several problem-specific strengthening mechanisms, including symmetry-breaking and route-connectivity inequalities, capacity-oriented bounds, and a novel forward-backward time search that identifies minimal infeasible subpaths and generates strengthened time-window feasibility cuts. These mechanisms tighten the master problem relaxation and substantially reduce redundant Benders iterations, enabling the rapid and exact solution of small- and medium-scale instances. 
    \item Thirdly, to tackle large-scale instances where exact methods become computationally prohibitive, a platooning-enhanced ALNS metaheuristic is developed. We design a tailored initial solution generation strategy and novel problem-oriented mechanisms, specifically the "Platoon Break" removal and "Platoon-guided" repair operators to actively orchestrate the formation of vehicle platoons. This approach improves search diversification and intensification through platoon-specific removal and repair operators, enabling the algorithm to obtain high-quality feasible solutions within short computation times.
    \item Fourthly, we conduct extensive computational experiments to evaluate the performance of algorithms and quantify the economic impact of modular platooning. The results indicate that the proposed Benders framework exhibits superior performance in terms of computational stability and speed compared to Gurobi. Furthermore, sensitivity analysis demonstrates the economic potential of modular operation: Platooning strategies reduce the total energy cost, with greater relative savings observed for clustered customer distributions in the tested instances, whereas increasing customer scale does not necessarily improve the saving percentage.
\end{itemize}

The remainder of this paper is organized as follows. Section \ref{sec:Literature review} provides a review of the literature. Section \ref{sec:Problem formulation} gives a formal description of the problem and the mathematical model. Section \ref{sec:Enhanced Benders decomposition} introduces an enhanced Benders algorithm, and an ALNS algorithm is developed to address large-scale instances in Section \ref{sec:Platooning-enhanced ALNS}. Section \ref{sec:Numerical experiments} shows the results of numerical experiments to validate the effectiveness of the proposed algorithms. Finally, conclusions and discussions are presented in Section \ref{sec:Conclusions}.

\section{Literature review}
\label{sec:Literature review}
The MAVVPP is an extension of the classical vehicle routing problem (VRP). It incorporates features such as multiple distribution centers, 
docking and splitting of MVs, simultaneous pickup and delivery, and large-scale network optimization. This section systematically reviews the literature along three closely related dimensions: First, we review recent advances in the modular vehicle routing problem (MVRP), focusing on how MVs affect delivery and scheduling flexibility. Second, we focus on constraint-handling mechanisms under simultaneous pickup and delivery (SPD) and multi-depot settings. Finally, we summarize the applications and evolution of BD algorithms in solving VRPs. Based on these reviews, the existing research gaps are also discussed.

\subsection{Applications of modular vehicles in logistics and transit networks}
Modular vehicles are distinguished from conventional fleets and traditional virtual platooning systems by their unique capability for physical en-route docking and splitting (\citealp{Wang2025104251}). This characteristic confers two fundamental advantages: the ability to consolidate multiple units into a train-like platoon for energy savings on shared path, and the ability to decouple individual units to serve dispersed nodes independently. A growing body of literature has sought to quantify and exploit these advantages, though the focus has been predominantly on public transit rather than logistics (\citealp{Liao2025101753}). 

In terms of public transit, \cite{Liu2021102331} demonstrated that integrating modular units into flexible route bus systems resolves the mismatch between fixed capacity and fluctuating demand, and a dynamic programming combined with heuristics was adopted. To substantiate the kinematic feasibility of such macroscopic routing models, \cite{Li2022102886} introduced a feasible cone approach at the micro control level, resolving route planning and safety constraints during close-proximity docking processes. Regarding structural reconfiguration in public transportation networks, \cite{Wang2025104251} investigated urban hub-and-spoke systems, proposing an in-bus transfer mechanism that enables passengers to move between docked mainline vehicles, and the problem is solved via customized heuristics. This concept of inter-module physical interaction is extended from emergency medical services, where \cite{Hannoun2022103694} enhanced response efficiency through en-route patient transfer strategies. To tackle operational stochasticity in public transport networks, \cite{Sun2025105127} constructed a bi-level decision framework integrating vehicle assembly and routing, using multi-agent reinforcement learning to achieve robust scheduling for electric fleets under uncertainty. Addressing the inherent range limitations of such electric fleets, \cite{Yi2025105292} further exploited the functional potential of modular connections by introducing modular energy provider units to mitigate range limitations. This approach realizes inter-vehicle energy flow, offering an active en-route charging solution that accounts for nonlinear battery characteristics.

In the realm of urban logistics, \cite{Rezgui2019537550} introduced a partially split charging mechanism to mitigate range anxiety in electric commercial fleets, enabling independent cargo modules to unload and recharge during operations, thereby optimizing fleet capacity via variable neighborhood search. Recently, \cite{Zhou2025104022} further formulated a MVRP that explicitly captures the energy saving of en-route docking and splitting operations and solved it via a tabu search algorithm benchmarked against CPLEX. Building upon such structural flexibility, a growing body of literature explores the potential of MVs in co-modal transportation, integrating passenger and freight mobility.

Bridging the transit and freight streams, \cite{Hatzenbuhler2023} pioneered hybrid modular formations for combined passenger and freight transport, demonstrating significant reductions in empty vehicle miles, adopting ALNS to handle the routing decision. \cite{Lin2024104545} subsequently developed a modular vehicle-based transit system that dynamically reconfigures specialized passenger and freight compartments at stations to satisfy dual demands, employing a two-stage heuristic to manage the multi-level decision structure. To further address the inherent privacy and operational complexities of integrated passenger-and-freight services, \cite{Sun2025103337} developed a branch-and-price algorithm under fixed platoon compositions that do not split en route, thereby preserving inter-route independence in the pricing subproblem. More recently, \cite{Ding202610103485} likewise proposed a branch-and-price in combination with an L-shaped method, but treated platooning purely as a capacity-allocation mechanism without embedding platooning savings into route costs. It is worth noting, however, that the tractability of branch-and-price in these two studies rests on different premises: the former relies on fixed platoon compositions that do not dissolve en route, preserving inter-route independence; the latter models platooning exclusively as a capacity allocation mechanism without capturing platooning savings in the objective, ensuring that each vehicle's route cost remains independent of other vehicles' routing decisions. Once en-route docking and splitting are permitted and their energy-saving effect is explicitly incorporated into route costs (as in the MAVVPP studied here), the cost of traversing any arc becomes dependent on how many vehicles traverse it, which undermines the independent pricing subproblem and poses significant difficulties for the conventional branch-and-price approach. \citet{ZhenZhang2025} considered this pricing difficulty in a passenger pickup and delivery problem with en-route platooning and proposed a branch-price-and-cut algorithm with a tailored labeling procedure.

\subsection{Vehicle routing problem with simultaneous pickup and delivery}
The vehicle routing problem with simultaneous pickup and delivery (VRPSPD) constitutes a critical variant of the classical VRP. Its fundamental challenge originates from the coexistence of pickup and delivery demands at customer locations, which gives rise to non-monotonic load variations along vehicle routes. In a seminal study on a public library distribution and collection network, \cite{Min1989377386} formally introduced the VRPSPD and identified mixed loading as the central difficulty, since the residual capacity must be verified at each service node. Building upon this foundation, \cite{Montane2006595619} developed a tabu search heuristic to manage these complex constraints, while \cite{Ai200916931702} further demonstrated the flexibility of metaheuristics in addressing such problems through a particle swarm optimization algorithm. Subsequent research extended the VRPSPD to integrate optimisation of increasingly complex logistics networks. In location-routing problems, \cite{Karaoglan2011} and \cite{Yu2016526549} studied the integration of facility location and SPD using branch-and-cut and simulated annealing, respectively, and \cite{Capelle2019121131} later advanced the exact stream through a column generation framework. For multi-echelon structures, \cite{Li2022261291} developed a branch-and-cut-and-price algorithm for the two-echelon capacitated vehicle routing problem with grouping constraints. \cite{Archetti2020886895} incorporated SPD into the inventory routing problem and showed that interval inequalities strengthen the linear relaxation considerably, illustrating how structural properties of SPD can be leveraged for computational efficiency.

More recent studies shift the focus toward operational flexibility, algorithmic scalability, and emerging transport modes. To address the massive order volumes in practice, \cite{Cavaliere2024103550} developed a fast iterated local search capable of solving ultra-large-scale instances containing tens of thousands of customers, underscoring the practical premium on near-linear-time scalability. In dynamic and uncertain environments, \cite{Wang2025109700} introduced cross-depot resource sharing and dynamic insertion strategies for multi-depot SPD networks under unpredictable demand. The pursuit of efficiency has also motivated the relaxation of conventional service constraints; for instance, \cite{Xu2024104488} demonstrated that allowing multiple visits to the same customer in an unpaired multi-commodity setting can substantially reduce transportation costs.

Parallel to these developments, the rise of autonomous collaborative transport has further enriched the SPD landscape. \cite{Jiang2024125137} and \cite{Ostermeier2025} investigated the collaborative delivery by trucks and drones/robots, respectively, and showed that SPD within heterogeneous fleets calls for a resolution of spatiotemporal and load synchronization issues. While these advances broaden the VRPSPD literature, the en-route docking and splitting of MVs under SPD's non-monotonic load dynamics, a defining feature of MAVVPP, has yet to be addressed.

\subsection{Application of Benders decomposition in VRPs}
Benders decomposition (BD), originally proposed by \cite{Benders1962}, is founded on a "divide-and-conquer" strategy that partitions complex problems into a mixed integer master problem and continuous subproblems, iteratively approximating the global optimum using dual information. Despite its theoretical elegance, the standard algorithm often faces convergence bottlenecks when it is applied to large-scale VRPs. To address this, the academic community has developed a series of acceleration strategies: \cite{Rei2008333345} introduced local branching to balance the trade-off between global exploration and local search, while the review by \cite{Rahmaniani2017} and the study by \cite{Fischetti2016} established a modern implementation framework, emphasizing the necessity of strengthening the MP's relaxation bounds through valid inequalities and embedding cut generation within the branch-and-bound tree via callback mechanisms. In handling complicated VRP variants characterized by multi-level decision coupling, BD demonstrates exceptional decoupling capabilities. \cite{Adulyasak2015851867} and \cite{Zhang2020160178} successfully leveraged Pareto-optimal cuts to disentangle inventory decisions from routing in production routing problems. To handle complex constraints, \cite{Fragkogios2024500514} demonstrated the efficacy of offloading time-dependent scheduling checks to Benders subproblems. However, while effective for independent fleets, such conventional decoupling strategies cannot straightforwardly address the intricate spatiotemporal synchronization and dynamic payload fluctuations inherent in modular VRPSPD. In the context of electrification, \cite{Calik2021105251} and \cite{Zhang2025137310} utilized this framework to resolve the intricate coupling between heterogeneous fleets and spatiotemporal electricity networks. 

Notably, certain recent studies involve logic closely related to MVs. \cite{Melo2025100117} adopted logic-based BD to manage capacity allocation in multi-compartment fuel delivery, while \cite{Rist2024836850} proposed a delayed disaggregation BD strategy for the active-passive VRP to handle vehicle synchronization. In the MAVVPP, MVs can travel independently or form platoons en route. The energy cost of traversing a shared arc depends on the number of MVs traveling together on that arc.

\begin{table*}[htbp]
  \centering
  \small
  \renewcommand{\arraystretch}{1.1}
  \setlength{\tabcolsep}{3pt} 
  \caption{Comprehensive comparison of problem characteristics and methodologies in related literature.}
  \label{tab:literature_comparison}
  \rmfamily 
  \resizebox{\textwidth}{!}{
  \begin{tabular}{l c c c c c c l}
    \toprule
    \textbf{Reference} & \textbf{Vehicle} & \textbf{Application} &\textbf{Depot} & \textbf{SPD} & \textbf{TW} & \textbf{Platoon}  & \textbf{Methodology} \\
    \midrule
    \cite{Rezgui2019537550} & MVs & Freight & Single &  &  &  & VNS \\
    \cite{Liu2021102331} & MVs & Passenger & Single &  &  &   & DP \& heuristic \\
    \cite{Hatzenbuhler2023} & MVs & Mixed & Multi & &  \cmark & \cmark  & ALNS \\
    \cite{Sun2025103337} & MVs & Mixed & Hub &  &  & \cmark & Branch-and-Price \\
    \cite{Wang2025104251} & MVs & Passenger & Hub & \cmark & \cmark &   & Heuristic \\
    \cite{Yi2025105292} & MVs & Passenger & Single &  &  & \cmark  & Solver \\
    \cite{Zhou2025104022} & MVs & Freight & Single &  &  & \cmark  & Tabu Search \\ \addlinespace
    \cite{Archetti2020886895} & CVs & Freight & Single & \cmark &  &  & Branch-and-Cut \\
    \cite{Li2022261291} & CVs & Freight & Single & \cmark & \cmark &  & B\&C\&P \\
    \cite{Cavaliere2024103550} & CVs & Freight & Single & \cmark & \cmark & & Metaheuristic \\
    \cite{Jiang2024125137} & T\&D & Freight & Single & \cmark & & & ALNS \\
    \cite{Xu2024104488} & CVs & Freight & Multi & \cmark & & & Branch-and-Cut \\
    \cite{Wang2025109700} & CVs & Freight & Multi & \cmark & \cmark & & NSGA-II \\ \addlinespace
    \cite{Fragkogios2024500514} & CVs & Freight & Single &  & \cmark & & Benders \\
    \cite{Rist2024836850} & AVs\&PVs & Freight & Single & \cmark & \cmark &  & Benders \\
    \cite{Melo2025100117} & Tankers & Freight & Single & & \cmark &   & Logic-Benders \\
    \midrule
    \textbf{This Paper} & MVs & Freight & Multi & \cmark & \cmark & \cmark & Enhanced Benders \& ALNS \\
    \bottomrule
  \end{tabular}
  } 
  
  \vspace{0.3em}
  \footnotesize\par
  \raggedright\scriptsize
  \textit{Note:} Hub: Hub-Spoke; CVs: Conventional Vehicles; T\&D: Truck \& Drone; \textbf{AVs\&PVs}: Active \& Passive Vehicles; TW: Time Windows; DP: Dynamic Programming; B\&C\&P: Branch-and-cut-and-price.
\end{table*}

\subsection{Research gaps}

According to the literature review, we have identified the following research gaps. Firstly, the potential of MVs in last-mile logistics has yet to be fully exploited. While MVs have been extensively investigated for public transit and passenger-freight co-modal studies, their application in last-mile logistics remains comparatively limited. The freight MVRP studies reviewed above focus mainly on single-depot delivery operations. Less attention has been paid to en-route platooning in multi-depot settings where vehicles provide simultaneous pickup and delivery within customer time windows. Secondly, from a methodological perspective, exact methods for en-route platooning have received limited attention in multi-depot freight routing with simultaneous pickup and delivery. While branch-and-price algorithms have been applied to MV routing under restrictive assumptions, such as fixed platoon compositions that do not dissolve en route (\citealp{Sun2025103337}), or platooning treated purely as capacity allocation without embedding savings into route costs (\citealp{Ding202610103485}), extending these formulations to the MAVVPP would require linking the energy cost of each shared arc to the number of vehicles traversing it together. Developing a tractable exact framework for this coupled regime thus remains a challenge. To bridge these gaps, we formulate the MAVVPP as a mixed-integer linear program and develop an enhanced Benders decomposition algorithm to solve it. To clearly position our work within the existing literature and highlight research gaps, Table \ref{tab:literature_comparison} provides a comprehensive comparison of problem characteristics and solution methodologies between our work and several representative related studies.

\section{Problem formulation}
\label{sec:Problem formulation}
In this section, we formally describe the MAVVPP. We begin by defining the mathematical notations and the underlying graph. Subsequently, an MILP model is presented, accounting for constraints, including vehicle capacity constraints, service time windows, and MV platooning constraints.

\subsection{Problem description}
The MAVVPP is defined on a directed graph $G = (\mathcal{V}, \mathcal{A})$. The node set $\mathcal{V} = \mathcal{D} \cup \mathcal{C} \cup \mathcal{D}'$ comprises three subsets: a set of origin depots $\mathcal{D}$, a set of customers $\mathcal{C}$ with specific service demands, and a set of dummy destination depots $\mathcal{D}'$ (corresponding to $\mathcal{D}$). The arc set $\mathcal{A} = \{(i, j): i\in\mathcal{V}_s,\ j\in\mathcal{V}_t,\ i\neq j\}$ represents the connectivity between nodes, where $\mathcal{V}_s=\mathcal{C}\cup\mathcal{D}$ and
$\mathcal{V}_t=\mathcal{C}\cup\mathcal{D}'$. The travel distances $d_{ij}$ satisfy the triangle inequality. In the numerical experiments, we use the Manhattan metric to represent travel on an urban grid. Each customer $i \in \mathcal{C}$ is associated with a non-negative delivery demand $q_i^+$ and a pickup demand $q_i^-$, and must be served within hard time windows $[e_i, l_i]$ with a service time $h_i$. The system utilizes a homogeneous fleet of MVs, each with a fixed capacity $Q$. Vehicles depart from an origin depot $d \in \mathcal{D}$ and, after serving a sequence of customers, must return to their origin depot (represented by $d' \in \mathcal{D}'$). During the delivery process, vehicles can perform flexible coupling and decoupling operations at any node $i \in \mathcal{V}$. Specifically, multiple MVs can dock into a single platoon to reduce aerodynamic drag and save energy costs, or split into independent units to serve different customers. The length of a platoon (i.e., the number of constituent MVs) is restricted to the feasible set $\mathcal{L}=\{1, 2, \dots, L\}$, where $L$ denotes the maximum allowable platoon length.

\begin{figure}[pos=!htbp]
\centering
\includegraphics[width = 0.68\textwidth]{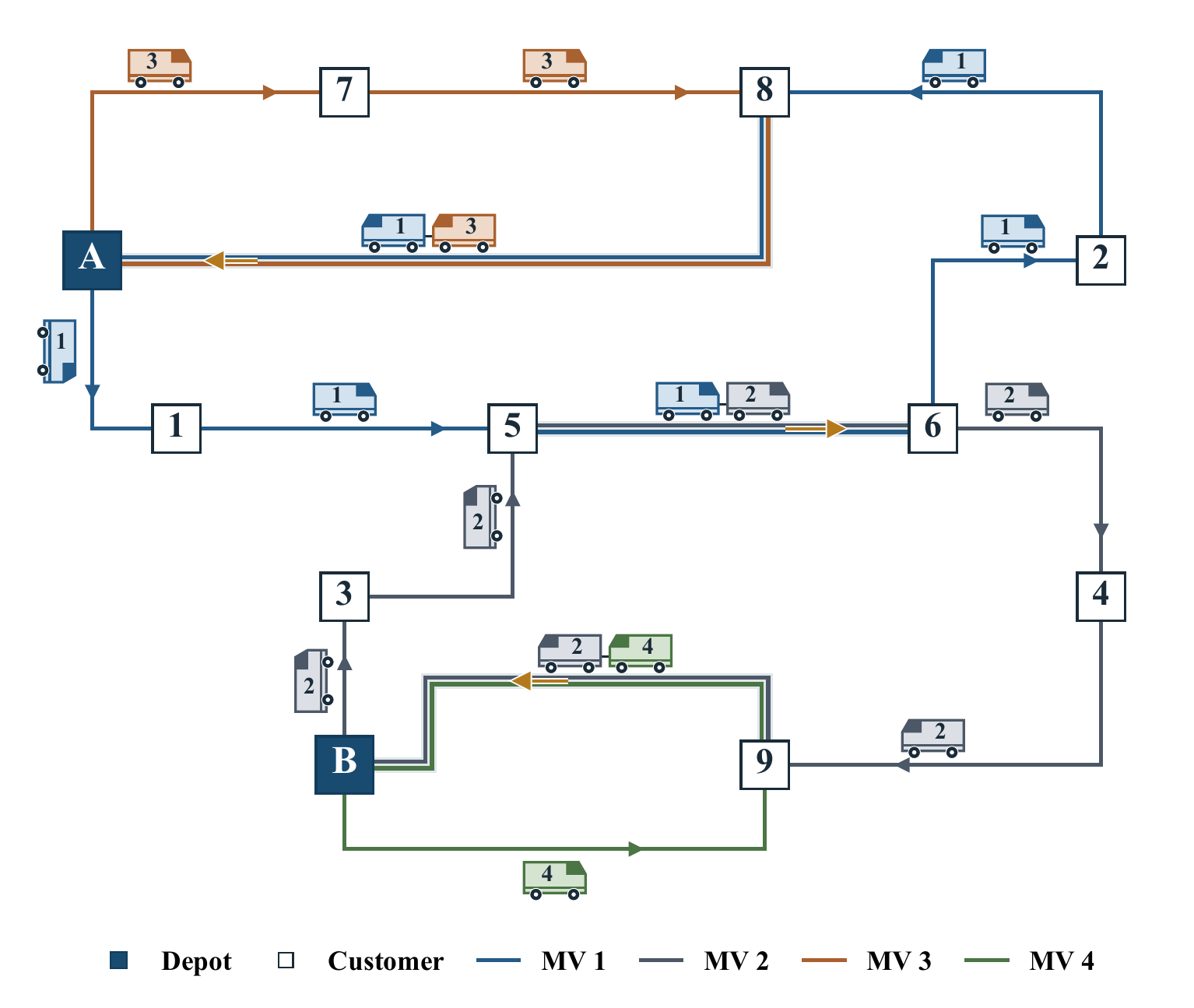}
\renewcommand{\figurename}{Figure}
\caption{Two depot delivery with platooning.}
\label{Picture of multi depot delivery with platooning}
\end{figure}

Figure \ref{Picture of multi depot delivery with platooning} illustrates a feasible solution for the MAVVPP involving nine customers, two depots, and four MVs. Vehicle 1 and vehicle 2 depart from depot A and depot B, respectively. They then converge at customer C5, where service is performed by vehicle 1 and a platoon is formed. This platoon travels to customer C6, completes the service, and subsequently splits into two independent MVs. Subsequently, vehicle 1 continues to serve customers C2 and C8, while vehicle 2 serves customers C4 and C9. In the return phase, vehicle 1 docks with vehicle 3, which has completed service at C7, at C8 to return to depot A. Similarly, vehicle 2 docks with vehicle 4 at C9 and returns to depot B.

The problem is formulated based on the following assumptions:
\begin{itemize}
    \item Each customer is served exactly once by a vehicle, and demand splitting is prohibited.
    \item Customer service and platoon reconfiguration (i.e., docking and splitting) at each customer node are represented as an integrated node operation. Platoon reconfiguration is assumed to be instantaneous, and vehicle departure from the node is permitted only upon completion of the integrated node operation.
\end{itemize}

\begin{proposition}
The MAVVPP is NP-hard. 
\end{proposition}
\begin{proof}
The proof is established by restriction. We show that the MAVVPP generalizes the classical vehicle routing problem with time windows (VRPTW), which is known to be NP-hard. Consider a restricted instance of the MAVVPP defined by the following conditions:
\begin{itemize}
    \item The set of depots is reduced to a single depot (i.e., $|D| = 1$);
    \item The pickup demand for all customers is zero (i.e., $q_i^- = 0, \forall i \in \mathcal{C}$);
    \item The maximum platoon length is restricted to 1 (i.e., $L=1$), which effectively forbids platooning operations.
\end{itemize}
Under these restrictions, the simultaneous pickup and delivery constraints vanish, the multi-depot vehicle assignment problem is trivialized, and the modular coupling constraints are relaxed. Consequently, the problem reduces to finding a set of routes for a homogeneous fleet to serve delivery demands from a single depot, which is exactly the definition of the VRPTW. Since the VRPTW is NP-hard (\citealp{Solomon1987}), and the MAVVPP contains the VRPTW as a special case, the MAVVPP is NP-hard.
\end{proof}

\subsection{Mathematical model}
\label{Mathematical model}
Table \ref{List of notations} provides the major notations used for the model.

\begin{table}[H]
\caption{List of notations}
\centering
\renewcommand{\arraystretch}{1.1}
\small
\rmfamily
\begin{tabularx}{\textwidth}{@{}l>{\raggedright\arraybackslash}X@{}}
\toprule
\multicolumn{2}{l}{\bfseries Indices and parameters} \\
\midrule
\multicolumn{2}{l}{\bfseries Sets:} \\
$\mathcal{C}$ & Set of customers, where $\mathcal{C} = \{1, \dots, n\}$ \\
$\mathcal{D}$ & Set of depots, where $\mathcal{D} = \{n+1, \dots, n+m\}$ \\
$\mathcal{D'}$ & Set of dummy depots, where $\mathcal{D'} = \{n+m+1, \dots, n+2m\}$ \\
$\mathcal{V}$ & $\mathcal{V} = \mathcal{D}\cup \mathcal C\cup \mathcal{D'}$, and $\mathcal{V}_s=\mathcal{C}\cup \mathcal{D}$, $\mathcal{V}_t=\mathcal{C}\cup \mathcal{D'}$ \\
$\mathcal{A}$ & Set of arc $(i,j)$, where $i\in\mathcal{V}_s,j\in\mathcal{V}_t$ and $i\neq j$ \\
$\mathcal{K} = \cup_{d\in D} \mathcal{K}_d$ & Set of all vehicles, where $\mathcal{K}_d$ denotes the set of vehicles from depot $d$ \\
$\mathcal{L} =\{1,2,...,L\}$& Set of feasible platoon sizes\\
\midrule
\multicolumn{2}{l}{\bfseries Parameters:} \\
$q_i^+, q_i^-$ & Delivery demand and pickup demand of customer $i \in \mathcal{C}$ \\
$d_{ij}$ & Distance of arc $(i,j)$ \\
$c^l_{ij}$ & Energy consumption cost of traversing arc $(i,j)$ with a platoon with $l$ MVs\\
$Q$ & Capacity of each MV \\
$L$ & Maximum platoon length \\
$[e_i, l_i]$ & Time windows of node $i\in\mathcal{V}$ \\
$v$ & Speed of each MV \\
$h_i$ & Duration of the integrated node operation at customer
$i\in\mathcal C$; $h_d=0$ for each $d\in\mathcal D$ \\
$\eta$ & Energy saving coefficient for MV platooning\\
$M$ & A sufficiently large constant used in the time related constraints\\
\midrule
\multicolumn{2}{l}{\bfseries Decision variables} \\
$x^k_{ij}$ & Binary variable equals to 1 if MV $k\in\mathcal{K}$ traverses arc $(i,j)\in \mathcal{A}$\\
$y^l_{ij}$ & Binary variable equals to 1 if a platoon with $l$ MVs traverses arc $(i,j)\in \mathcal{A}$ \\
$\omega^k_i$ & Binary variable equals to 1 if customer $i\in\mathcal{C}$ is served by vehicle $k\in\mathcal{K}$ \\
$a^k_i$ & Arrival time of vehicle $k\in\mathcal{K}$ at node $i\in\mathcal{V}_t$ \\
$\alpha_i$ & Start time of the integrated node operation at customer
$i\in\mathcal C$, for depots, $\alpha_d=e_d$ is fixed \\
$\delta^k_{ij}$ & Load of vehicle $k$ on arc $(i,j)\in \mathcal{A}$ \\
\bottomrule
\end{tabularx}
\par\noindent\parbox{\textwidth}{\raggedright\rmfamily \textit{Note:} For each origin depot $d\in\mathcal D$, the corresponding dummy destination depot is denoted by $d'=d+m\in\mathcal D'$.\par}
\label{List of notations}
\end{table}

\subsubsection{Objective function}
\label{Objective function}
The objective of the MAVVPP is to minimize the total energy cost: 
\begin{equation}
\label{obj01}
\min Z=\sum_{i\in\mathcal{V}_s}\sum_{j\in\mathcal{V}_t} \sum_{l\in\mathcal{L}} c_{ij}^l y_{ij}^l
\end{equation}
Following the simplified energy model proposed by \cite{Fu2023104191}, we define the platooning efficiency factor $\eta$, which reflects the reduction in per-vehicle energy consumption as the platoon size increases. For a platoon of length $l$ traversing arc $(i,j) \in \mathcal{A}$, the energy cost is defined as
$$c_{ij}^l=d_{ij}\cdot l [1-\eta(l-1)].$$
This formulation captures the fact that the average operating cost per MV decreases with the platoon size (up to the upper bound (UB) $L$), due to improved energy efficiency.

\subsubsection{Constraints}

In this subsection, we introduce the constraints used in detail.

\noindent$\bullet$\quad \textit{\textbf{Flow conservation constraints.}}
Constraints \eqref{cons2} enforce flow balance, ensuring that the number of vehicles arriving at customer location $j$ is equal to the number of vehicles departing from customer $j$. Constraints \eqref{cons3} govern fleet deployment, ensuring that each vehicle $k$ belonging to depot $d$ is used at most once and, if dispatched, must originate from and return to its designated depot. In addition, for any vehicle $k\in\mathcal K_d$, arcs representing departures from origin depots other than $d$, or returns to dummy depots other than the corresponding $d'$, are not included in the model. Equivalently, the associated routing variables are fixed to zero during preprocessing.
\begingroup
\allowdisplaybreaks[2]
\begin{gather}
\sum_{i \in \mathcal{V}_s} x^{k}_{ij} = \sum_{i \in \mathcal{V}_t} x^{k}_{ji} \le 1, \quad \forall k \in \mathcal{K}, j \in \mathcal{C} \label{cons2} \\
\sum_{j \in \mathcal{C}} x^{k}_{dj} = \sum_{i \in \mathcal{C}} x^{k}_{id^\prime} \leq 1, \quad \forall k \in \mathcal{K}_d, d\in \mathcal{D} \label{cons3}
\end{gather}
\endgroup
\noindent$\bullet$\quad \textit{\textbf{Vehicle load constraints.}} Constraints \eqref{cons4} govern the dynamics of the vehicle load along the route. Constraints \eqref{cons5} define the initial load of vehicle $k$ departing from depot $d$. Furthermore, constraints \eqref{cons6} ensure that the load on any vehicle does not exceed the vehicle capacity $Q$.
\begingroup
\allowdisplaybreaks[2]
\begin{gather}
\sum_{i\in \mathcal{V}_s} \delta_{ij}^k -\sum_{i\in \mathcal{V}_t} \delta_{ji}^k=(q_j^+-q_j^-)\omega_j^k, \quad \forall j \in \mathcal{C}, k\in \mathcal{K} \label{cons4} \\
\sum_{j\in\mathcal{C}}\delta_{dj}^k=\sum_{i\in \mathcal{C}}\omega_i^k q_i^+, \quad \forall k \in\mathcal{K}_d, d \in \mathcal{D} \label{cons5} \\
\delta_{ij}^k\leq Q x_{ij}^k, \quad \forall i \in \mathcal{V}_s, j \in \mathcal{V}_t, k \in \mathcal{K} \label{cons6}
\end{gather}
\endgroup

\noindent$\bullet$\quad \textit{\textbf{Customer service constraints.}} Constraints \eqref{cons7} guarantee that each customer is served exactly once. Constraints \eqref{cons8} enforce that if customer $j$ is assigned to vehicle $k$ ($\omega_j^k=1$), then at least one arc must enter node $j$ in the route of vehicle $k$.
\begingroup
\allowdisplaybreaks[2]
\begin{gather}
\sum_{k \in \mathcal{K}} \omega^k_i = 1, \quad \forall i \in \mathcal{C} \label{cons7} \\
\sum_{i \in \mathcal{V}_s} x^{k}_{ij} \geq \omega^k_j, \quad \forall j \in \mathcal{C}, k \in \mathcal{K} \label{cons8}
\end{gather}
\endgroup
\noindent$\bullet$\quad \textit{\textbf{Vehicle platoon constraints.}} Constraints \eqref{cons9} restrict that at most one platoon configuration is active on each arc.
Constraints \eqref{cons10} ensure the total number of vehicles traversing the arc to the corresponding platoon size variable $y_{ij}^l$. Together, they enforce that $y_{ij}^l=1$ if and only if the platoon size equals $l$.
\begingroup
\allowdisplaybreaks[2]
\begin{gather}
\sum_{l \in \mathcal{L}} y^{l}_{ij} \leq 1, \quad \forall i \in \mathcal{V}_s, j\in \mathcal{V}_t \label{cons9} \\
\sum_{k \in \mathcal{K}} x^{k}_{ij} = \sum_{l\in\mathcal{L}}l \cdot y_{ij}^l, \quad \forall i \in \mathcal{V}_s, j\in \mathcal{V}_t \label{cons10}
\end{gather}
\endgroup
\noindent$\bullet$\quad \textit{\textbf{Time windows constraints.}} Constraints \eqref{cons13}--\eqref{cons15a} are time windows constraints. Specifically, constraints \eqref{cons13} capture the travel time for vehicle $k$ along arc $(i,j)$, constraints \eqref{cons14} ensure that the start time of the integrated node operation at each customer $i$ cannot start before the vehicle's arrival time $a_i^k$, and constraints \eqref{cons15} enforce the start time $\alpha_i$ must lie within the time windows $[e_i, l_i]$.
\begingroup
\allowdisplaybreaks[2]
\begin{gather}
\alpha_i+\frac{d_{i j}}{v}+h_i-M\left(1-x_{i j}^k\right) \leq a_j^k, \quad \forall i \in \mathcal{V}_s, j\in \mathcal{V}_t,k \in\mathcal{K} \label{cons13} \\
a_i^k\leq \alpha_i, \quad \forall i \in \mathcal{C}, k \in\mathcal{K} \label{cons14} \\
e_i \leq \alpha_i \leq l_i, \quad \forall i \in \mathcal{C} \label{cons15}
\end{gather}
\endgroup
Each dispatched vehicle must return to its origin depot $d$ by its closing time. The corresponding dummy destination depot $d'=d+m$ has the same closing time, $l_{d'}=l_d$. Thus,
\begin{equation}
\tag{13a}\label{cons15a}
a_{d'}^k \leq l_{d'}, \quad \forall d\in\mathcal{D},\ k\in\mathcal{K}_d.
\end{equation}
In \eqref{cons13}, $M$ denotes a sufficiently large constant used to deactivate the
time propagation constraint when arc $(i,j)$ is not traversed by vehicle $k$.
Specifically, $M$ can be set as $M=\max_{i\in\mathcal{V}_s,\ j\in\mathcal{V}_t,\ i\neq j}
\{\bar{\alpha}_i+h_i+d_{ij}/v\}$, where $\bar{\alpha}_i=l_i$ for
$i\in\mathcal{C}$ and $\bar{\alpha}_i=e_i$ for $i\in\mathcal{D}$.

\noindent$\bullet$
\quad \textit{\textbf{Decision variables.}} Constraints \eqref{cons16}--\eqref{cons21} define the domains of the decision variables.
\begingroup
\allowdisplaybreaks[2]
\begin{gather}
x^{k}_{ij} \in \{0,1\}, \quad \forall i \in \mathcal{V}_s, j\in \mathcal{V}_t, k \in \mathcal{K} \label{cons16} \\
y^{l}_{ij} \in \{0,1\}, \quad \forall l \in \mathcal{L}, i \in \mathcal{V}_s, j\in \mathcal{V}_t \label{cons17} \\
\omega^k_i \in \{0,1\}, \quad \forall i \in \mathcal{C}, k \in \mathcal{K} \label{cons18} \\
a^k_i \geq 0, \quad \forall i \in \mathcal{V}_t, k \in \mathcal{K} \label{cons19} \\
\alpha_i \geq 0, \quad \forall i \in \mathcal{C} \label{cons20} \\
\delta_{ij}^k\geq 0, \quad \forall i\in \mathcal{V}_s,j\in\mathcal{V}_t, k\in\mathcal{K} \label{cons21}
\end{gather}
\endgroup

\section{Enhanced Benders decomposition}
\label{sec:Enhanced Benders decomposition}
Given that the proposed model constitutes an NP-hard MILP characterized by strongly coupled constraints, solving it using commercial solvers can easily lead to the curse of dimensionality. To address this computational challenge, this section proposes an enhanced BD algorithm. To circumvent the slow convergence of BD, we have incorporated valid inequalities tailored to the characteristics of MVs. These enhancements effectively tighten the lower bound (LB) of the linear relaxation and mitigate redundant iterations. The remainder of this section details the algorithmic framework, the mathematical reformulation, and the design of the valid inequalities.

\subsection{Modelling reformulation}
\begin{figure}[pos=!htbp]
\centering
\includegraphics[width = 0.78\textwidth]{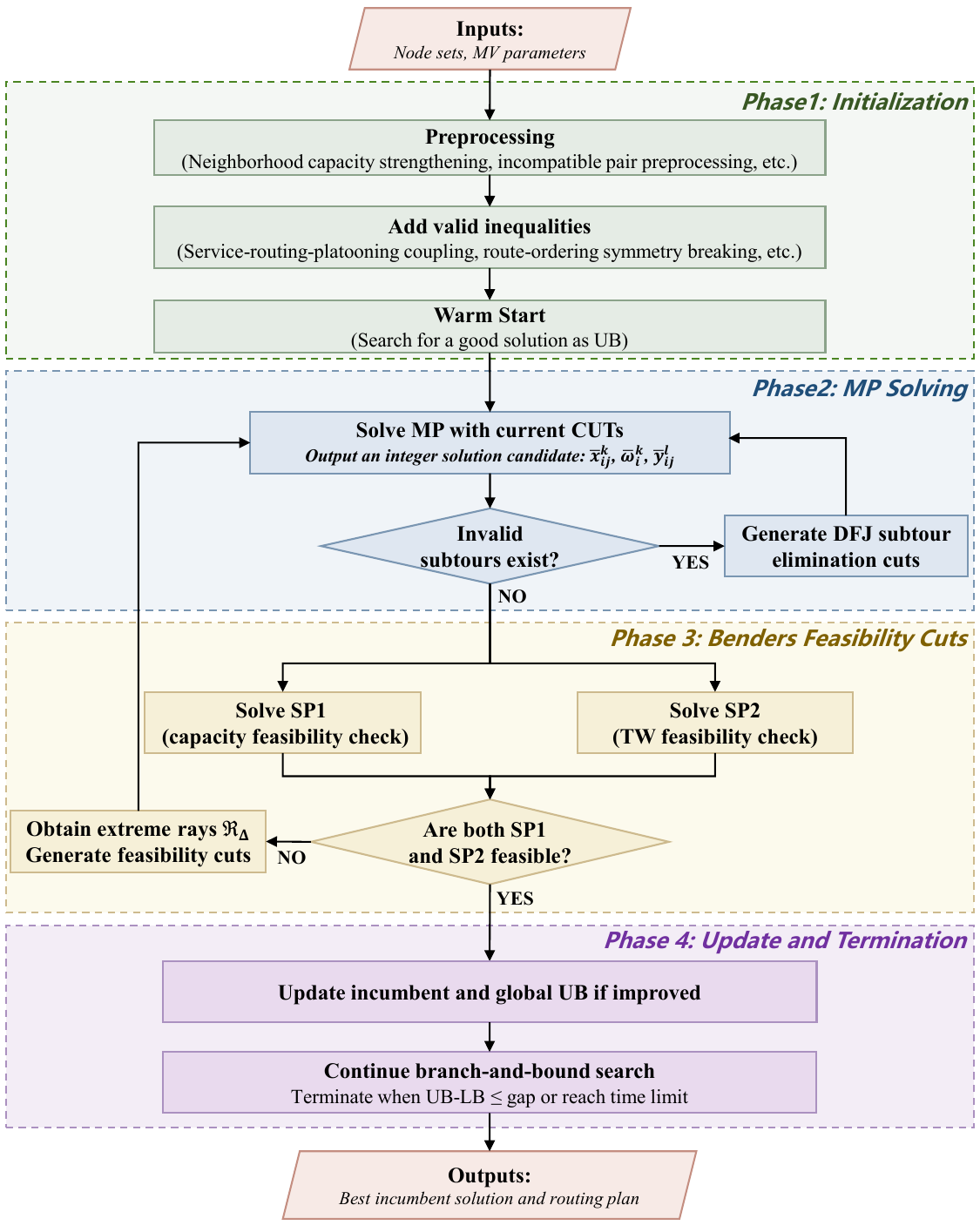}
\renewcommand{\figurename}{Figure}
\caption{Flowchart of enhanced Benders decomposition for the MAVVPP.}
\label{Flowchart of enhanced Benders decomposition for MAVVPP}
\end{figure}

This section performs BD on the primal model. We exploit its block angular structure to decompose the problem by partitioning the decision variables. Specifically, binary variables relating to customer allocation, routing planning, and platoon decision-making are retained in the MP, while continuous variables associated with vehicle load and temporal decisions are separated into two feasibility SPs. Once the routes are determined in the MP, the SPs independently verify the feasibility of the capacity and time windows constraints. As illustrated in the flowchart for the enhanced BD (Figure \ref{Flowchart of enhanced Benders decomposition for MAVVPP}), the solution process is divided into four phases, namely initialization, solution of the MP with subtour elimination, generation of Benders feasibility cuts, and incumbent updates and termination checks. 

\subsubsection{Master problem}
The MP serves as a relaxation of the primal model, retaining only the binary variables (i.e., $x_{ij}^k$, $y_{ij}^l$, and $\omega_i^k$). Its objective is to minimize the total energy cost, which provides a valid LB on the global optimum.
$$
\begin{aligned}
\label{mpobj01}
\min Z=&\ \sum_{i\in\mathcal{V}_s}\sum_{j\in\mathcal{V}_t} \sum_{l\in\mathcal{L}} c_{ij}^l y_{ij}^l \\
\text{s.t. }\quad & \eqref{cons2}-\eqref{cons3}, \eqref{cons7}-\eqref{cons10}, \eqref{cons16}- \eqref{cons18},\\
&CUTs.
\end{aligned}
$$
Following that, the MP is subject to a subset of the primal constraints plus a cut pool (denoted CUTS). This pool aggregates Benders feasibility cuts returned by the subproblems over the course of the iterations, alongside valid inequalities introduced to strengthen the model, eliminating infeasible routes.
\subsubsection{Subproblem-1}
Given the routing and assignment decisions (i.e., $\bar{x}_{ij}^k$, $\bar{\omega}_i^k$) from the MP, subproblem-1 checks the feasibility of the proposed routing scheme with respect to vehicle capacity constraints for simultaneous pickup and delivery operations.
$$
\begin{aligned}
\label{spobj02}
\min\quad & 0\\
\text{s.t. }\quad & \eqref{cons4}-\eqref{cons6}, \eqref{cons21}.\\
\end{aligned}
$$
As subproblem-1 is a feasibility problem, it is formulated with a trivial objective function of minimizing 0. Infeasibility of this subproblem for a given MP solution implies that the planned routes exceed vehicle capacity $Q$ (i.e., overloading). A corresponding Benders feasibility cut is then generated and added to the MP to exclude this infeasible solution.
\subsubsection{Dual subproblem-1}
The dual variables associated with constraints \eqref{cons4}-\eqref{cons6} are
$\Lambda=\{\lambda^k_{i}\in \mathbb{R}|k\in \mathcal{K},i\in \mathcal{C}\}$, $\Gamma=\{ \gamma^k_{d}\in \mathbb{R}|d \in \mathcal{D}, k\in \mathcal{K}_d\}$, $\Upsilon=\{\upsilon^k_{ij}\leq 0|k\in \mathcal{K},i\in \mathcal{V}_s,j\in \mathcal{V}_t\}$.
\begin{align}
\label{dspobj01}
\max \quad &Z=\sum_{j\in\mathcal{C}}\sum_{k\in\mathcal{K}}\lambda_{j}^k(q_j^+-q^-_j)\bar{\omega}_j^k+\sum_{d\in\mathcal{D}}\sum_{k\in\mathcal{K}_d}\gamma_d^k \sum_{i\in\mathcal{C}} q_i^+\bar{\omega}^k_i+Q\sum_{k\in\mathcal{K}}\sum_{i\in\mathcal{V}_s}\sum_{j\in\mathcal{V}_t}\bar{x}_{ij}^k\upsilon_{ij}^k\\
\text{s.t. }\quad
& \lambda_j^k+\gamma_d^k+\upsilon_{dj}^k\leq 0, \quad \forall d\in\mathcal{D}, j\in\mathcal{C},k\in\mathcal{K}_d\\
& -\lambda_i^k+\lambda_j^k+\upsilon_{ij}^k\leq 0, \quad \forall i\in\mathcal{C},j\in\mathcal{C},k\in\mathcal{K}\\
& -\lambda_i^k+\upsilon_{id'}^k\leq 0, \quad \forall d \in \mathcal{D}, k\in \mathcal{K}_d, i\in \mathcal{C}\\
& \Lambda, \Gamma, \Upsilon.
\end{align}
Let $\Delta_1$ denote the polyhedron defined by the constraints of the dual subproblem, let $\mathcal{P}_{\Delta_1}$ and $\mathcal{R}_{\Delta_1}$ be the sets of extreme points and extreme rays defined by $\Delta_1$, respectively. If the primal subproblem is infeasible, the dual subproblem is unbounded. Consequently, an extreme ray from $\mathcal{R}_{\Delta_1}$ can be extracted to generate a Benders feasibility cut, which is imposed on the MP as follows:

\textbf{Feasibility cuts}:
\begin{align}0 \geq &\sum_{j\in\mathcal{C}}\sum_{k\in\mathcal{K}}\lambda_{j}^k(q_j^+-q^-_j)\omega_j^k+\sum_{d\in\mathcal{D}}\sum_{k\in\mathcal{K}_d}\gamma_d^k \sum_{i\in\mathcal{C}}q_i^+\omega^k_i+Q\sum_{k\in\mathcal{K}}\sum_{i\in\mathcal{V}_s}\sum_{j\in\mathcal{V}_t}x_{ij}^k\upsilon_{ij}^k\end{align}

\subsubsection{Subproblem-2}
Similar to subproblem-1, subproblem-2 is also a feasibility problem. Given the routing decisions $\bar{x}$ determined by the MP, it checks whether the vehicle routes can be scheduled jointly within the customer time windows and depot closing times. It is formulated as
$$
\begin{aligned}
\label{spobj03}
\min\quad & 0\\
\text{s.t. }\quad &\eqref{cons13}--\eqref{cons15},\ \eqref{cons15a},\ \eqref{cons19}--\eqref{cons20} \quad (x=\bar{x}).\\
\end{aligned}
$$

\subsubsection{Dual subproblem-2}
For deriving the dual, constraints \eqref{cons15} are equivalently separated as
$-\alpha_i\leq-e_i$ and $\alpha_i\leq l_i$, respectively. The associated dual variables to constraints \eqref{cons13}-\eqref{cons15} are
$\Pi=\{\pi_{ij}^k\leq 0\mid k\in\mathcal{K}, i\in\mathcal{V}_s,j\in\mathcal{V}_t\}$,
$\Sigma=\{\sigma_i^k\leq 0\mid k\in\mathcal{K}, i\in\mathcal{C}\}$,
$\mathrm{T}=\{\tau_i\leq 0\mid i\in\mathcal{C}\}$, and
$\Phi=\{\phi_i\leq 0\mid i\in\mathcal{C}\}$. Let $\mu_{kd}\leq 0$ denote the dual variable for \eqref{cons15a} for $d\in\mathcal{D}$ and $k\in\mathcal{K}_d$. For convenience, set $\mu_{kd}=0$ for $k\notin\mathcal{K}_d$. Since $\alpha_d=e_d$ is fixed at each origin depot, let $g_i=e_i$ for $i\in\mathcal{D}$ and $g_i=0$ for $i\in\mathcal{C}$.
\begin{align}
\label{dspobj02}
\max\quad 
Z
=&
\sum_{k\in\mathcal{K}}
\sum_{i\in\mathcal{V}_s}
\sum_{j\in\mathcal{V}_t}
\pi_{ij}^k
\left[
M(1-\bar{x}_{ij}^k)-d_{ij}/v-h_i-g_i
\right]
+\sum_{i\in\mathcal{C}}
\left(
-\tau_i e_i+\phi_i l_i
\right)
+\sum_{d\in\mathcal{D}}\sum_{k\in\mathcal{K}_d}\mu_{kd}l_{d'}
\\
\text{s.t.}\quad
&
-\sum_{i\in\mathcal{V}_s}\pi_{ij}^k+\sigma_j^k\leq 0,
\quad \forall j\in\mathcal{C}, k\in\mathcal{K},
\\
&
-\sum_{i\in\mathcal{V}_s}\pi_{id'}^k+\mu_{kd}\leq 0,
\quad \forall d\in\mathcal{D},\ k\in\mathcal{K},
\\
&
\phi_i-\tau_i-\sum_{k\in\mathcal{K}}\sigma_i^k
+\sum_{k\in\mathcal{K}}\sum_{j\in\mathcal{V}_t}\pi_{ij}^k
\leq 0,
\quad \forall i\in\mathcal{C},
\\
&
\Pi,\Sigma,\mathrm{T},\Phi,\quad \mu_{kd}\leq 0 \quad \forall d\in\mathcal{D},\ k\in\mathcal{K}_d.
\end{align}
Similar to subproblem-1, let $\Delta_2$ denote the polyhedron defined by the constraints of the dual subproblem, and let $\mathcal{P}_{\Delta_2}$ and $\mathcal{R}_{\Delta_2}$ be the sets of extreme points and extreme rays defined by $\Delta_2$, respectively. If subproblem-2 is infeasible, we use an extreme ray $(\hat{\pi},\hat{\sigma},\hat{\tau},\hat{\phi},\hat{\mu})\in\mathcal{R}_{\Delta_2}$ with positive dual objective at $\bar{x}$ to add the following feasibility cut to the MP.

\textbf{Feasibility cuts}:
\begin{equation}
\begin{aligned}
0 \geq {} &\sum_{k\in\mathcal{K}}\sum_{i\in\mathcal{V}_s}\sum_{j\in\mathcal{V}_t}\hat{\pi}_{ij}^k\left[M(1-x_{ij}^k)-d_{ij}/v-h_i-g_i\right]+\sum_{i\in\mathcal{C}}(-\hat{\tau}_i e_i+\hat{\phi}_i l_i)+\sum_{d\in\mathcal{D}}\sum_{k\in\mathcal{K}_d}\hat{\mu}_{kd}l_{d'}.
\end{aligned}
\end{equation}

\begin{theorem}
The proposed BD 
terminates in a finite number of iterations 
and converges to a globally optimal solution 
of the MAVVPP.
\end{theorem}
\begin{proof}
The proof is established in two parts: demonstrating the finite termination of the algorithm and proving its convergence to the global optimum. 
\begin{enumerate}
    \item \textbf{Finite termination:} The MP is restricted to binary variables, encompassing three sets of core decisions: vehicle routing ($x_{ij}^k$), customer assignment ($\omega_i^k$), and platoon decision ($y_{ij}^l$). Given the finiteness of the node set $\mathcal{V}$, the vehicle fleet set $\mathcal{K}$, and the maximum platoon length $\mathcal{L}$, the discrete solution space of the MP, denoted $S$, is strictly finite with a bound ($|S|<+\infty$). At each iteration of the proposed BD, solving the MP yields a candidate integer solution $(\bar{x}, \bar{y}, \bar{\omega})$. If this candidate solution violates the vehicle capacity constraints, customer time windows, or depot closing times, the associated primal subproblem (SP1 or SP2) is infeasible. By the strong duality theorem, the infeasibility of the primal subproblem implies the unboundedness of its corresponding dual subproblem. We thus retrieve an extreme ray from the finite set of extreme rays ($\mathcal{R}_{\Delta_1}$ or $\mathcal{R}_{\Delta_2}$) of the dual polyhedron ($\Delta_1$ or $\Delta_2$), and use this extreme ray to generate a feasibility cut. Combined with the Dantzig-Fulkerson-Johnson (DFJ) subtour elimination constraints \citep{Dantzig1954393410}, the generated feasibility cuts form a family of strictly valid inequalities that permanently remove the identified infeasible solution configuration from the MP's feasible region. Critically, the finiteness of $\mathcal{S}$ and the finite number of extreme rays of the dual polyhedra collectively ensure that no previously enumerated infeasible solution can be revisited in subsequent iterations. This property provides a mathematical guarantee that the algorithm will terminate in a finite number of iterations.
    \item \textbf{Global optimality:} For the primal mixed integer programming formulation of the MAVVPP, the objective function is fully captured by the MP, as it depends solely on the platooning variables $y_{ij}^l$ and the coefficients $c_{ij}^l$. In contrast, the two subproblems SP1 and SP2 are designed as feasibility problems with a trivial zero objective function. This structural decomposition ensures that, at any iteration $k$, the optimal objective value of the MP, denoted $Z_{MP}^{(k)}$, constitutes a valid and non-decreasing LB on the global optimal value of the primal problem. Moreover, all constraints added to the MP, including feasibility cuts, DFJ subtour elimination constraints, and preprocessing-derived valid inequalities, are strictly optimality preserving: They only prune infeasible regions of the solution space, and do not exclude any feasible solutions. Upon finite termination, the incumbent solution $(\bar{x}^*, \bar{y}^*, \bar{\omega}^*)$ satisfies all constraints and valid inequalities in the MP, and is simultaneously feasible for both primal subproblems SP1 and SP2. At this convergence point, the LB coincides with the UB ($LB = UB$), which proves that the proposed algorithm returns a globally optimal solution. 
\end{enumerate}
\end{proof}

\subsection{Acceleration strategies}
\label{Acceleration strategies}
To improve the computational efficiency of the algorithm, this section introduces several acceleration strategies: preprocessing techniques, valid inequalities, and dynamic cut generation tailored to time feasibility checks.

\subsubsection{Strengthened feasibility cuts for time windows}
From the solution of the MP, we extract the active arc sets corresponding to each vehicle. Specifically, the arcs for which the decision variable $x^k_{ij} = 1$ are grouped by the vehicle index $k$. For each group of active arcs, we take a depot node $d \in D$ as the route origin, sequentially concatenate subsequent active arcs until the route terminates at a dummy depot node $d' \in D'$, and ultimately generate the complete set of routes for each vehicle. 

To avoid generating weak global route cuts, a "forward-backward time search", inspired by logic-based Benders decomposition (\citealp{Hooker2024}), is designed to identify and eliminate the minimal infeasible route. The detailed procedure is as follows:
\begin{itemize}
    \item \textbf{Forward search.} Let the extracted route sequence be $P=(i_0,i_1,...,i_p)$, where $i_0$ is the depot. We take the start time of the depot's time windows as the departure time. For the $c$-th node along the route, the arrival time $A_{i_c}$ at the current node $i_c$ is computed using the travel time $d_{i_{c-1},i_c}/v$ and the departure time of the preceding node. The service start time for the current node is set to the maximum value between the start time of its time windows $e_{i_c}$ and the computed arrival time. If at a certain node $i_f$, the computed arrival time exceeds the end time of the node's time windows (i.e., $A_{i_f} > l_{i_f}$), it is considered that the route violates the time windows constraint.
    \item \textbf{Backward search.} We define $L_{i_u}$ as the "latest service start time" at node $i_u$ required to satisfy subsequent time windows. Setting $L_{i_f} = l_{i_f}$, we recursively compute backward: $L_{i_u} = \min(l_{i_u}, L_{i_{u+1}} - d_{i_u,i_{u+1}}/v - h_{i_u})$. Through backward checking, we identify the largest index $r$ ($r < f$) where the earliest allowable service time $e_{i_r}$ inherently causes the delay. The subroute $P_{sub} = (i_r, i_{r+1}, \dots, i_f)$ is then identified as the minimal infeasible subpath (i.e., a continuous segment of the route) responsible for the time windows violation.
    \item \textbf{Generation of feasibility cuts.} For the identified infeasible routes $P_{sub}$ composed of the arc set $\{(i_r,i_{r+1}),(i_{r+1},\allowbreak i_{r+2}),\dots,(i_{f-1},i_f)\}$, we formulate the following constraints based on the decision variable $x^k_{ij}$: $$\sum_{c=r}^{f-1} x^k_{i_c,i_{c+1}} \leq f-r-1.$$ 
    These constraints are intended to ensure that at least one arc in the arc set corresponding to the minimal infeasible route is not chosen by vehicle $k$, thereby forcing the MP to avoid this violating route in subsequent iterations.
    \item \textbf{Strengthened feasibility cuts.} The aforementioned feasibility cuts eliminate only an infeasible route at a time. To accelerate the convergence of the MP, we introduce a lifting technique to strengthen this cut.

    By removing the final violating node $i_f$ from the subroute $P_{sub}$, we define the remaining segment as the prefix route $P_{pre} = (i_r, i_{r+1}, \dots, i_{f-1})$. Once a vehicle sequentially completes $P_{pre}$ and arrives at node $i_{f-1}$, its earliest possible departure time is determined. We define $\mathcal{F}(P_{pre})$ as the set of all subsequent nodes that cannot be reached within their respective time windows after traversing the prefix route $P_{pre}$. Evidently, the node $i_f$ inherently belongs to set $\mathcal{F}(P_{pre})$. If a vehicle travels along $P_{pre}$, visiting any node within $\mathcal{F}(P_{pre})$ immediately afterward will inevitably lead to a time windows violation. Therefore, by merging these potentially infeasible branches, we can formulate the following strengthened time windows feasibility cut:
    $$\sum_{c=r}^{f-2} x_{i_c, i_{c+1}}^k + \sum_{j \in \mathcal{F}(P_{pre})} x_{i_{f-1}, j}^k \le f - r - 1.$$
    By aggregating the variables $x_{i_{f-1}, j}^k$ associated with multiple infeasible branches, this strengthened cut can effectively eliminate a larger portion of the infeasible region in the linear relaxation of the MP, without increasing the total number of constraints.
\end{itemize}

\subsubsection{Subtour elimination}
The MP relaxes connectivity constraints in its initial formulation, such that its integer solution $\bar{x}$ may contain invalid subtours—closed loops of customers that are disconnected from the corresponding depot, violating topological feasibility. To address this, for each vehicle $k\in\mathcal{K}$, we first construct the support graph $G^k(\bar{x}) = (\mathcal{V}, \mathcal{E}^k(\bar{x}))$ induced by $\bar{x}$, where $\mathcal{E}^k(\bar{x})$ includes all arcs $(i,j) \in \mathcal{A}$ for which $\bar{x}_{ij}^k=1$; using a linear-time breadth-first search (BFS), we then partition the customer set $\mathcal{C}$ into connected components, and any component $S_b^k \subseteq \mathcal{C}$ that is disconnected from the origin depot of vehicle $k$ corresponds to an invalid subtour. For each such $S_b^k$, we add the DFJ subtour elimination cut to the MP:$$\sum_{i \in S_b^k} \sum_{j \in S_b^k, j\neq i}x_{ij}^k \leq |S_b^k| - 1,\forall k\in \mathcal K$$ which limits the number of arcs within $S_b^k$ to break the closed loop, and only after this connectivity check (and subtour elimination) is complete do we proceed to verify the solution against time windows and capacity constraints.

\subsubsection{Preprocessing}
To reduce the solution search space and computational complexity, we apply a preprocessing step to identify and eliminate infeasible arcs before solving the model. Variables corresponding to infeasible traversals are fixed to zero based on time windows and capacity constraints.

\begin{itemize}
    \item \textbf{Neighborhood capacity strengthening.} Instead of checking capacity constraints for all possible customer subsets (which is computationally prohibitive), we target spatial clusters where capacity violations are most likely to occur in relaxed solutions. For each customer $i \in \mathcal{C}$, we define a neighborhood set $\mathcal{N}_i$ consisting of customer $i$ and its $m$ nearest neighbors (e.g., $r_m=5$). The minimum number of vehicles required to serve this cluster is based on demand: $$
            k_{\min}(\mathcal{N}_i) = \max \left\{ \left\lceil \frac{\sum_{j \in \mathcal{N}_i} q_j^+}{Q} \right\rceil, \left\lceil \frac{\sum_{j \in \mathcal{N}_i} q_j^-}{Q} \right\rceil \right\}. \nonumber$$If $k_{\min}(\mathcal{N}_i) > 1$, we add a localized capacity cut to enforce that at least $k_{\min}(\mathcal{N}_i)$ vehicles must enter the neighborhood $\mathcal{N}_i$, since a single vehicle cannot satisfy the aggregate demand of this cluster: $$\sum_{k \in \mathcal{K}} \sum_{u \notin \mathcal{N}_i, v \in \mathcal{N}_i} x_{uv}^k \ge k_{\min}(\mathcal{N}_i).$$This preprocessing step strengthens the LB of the linear relaxation by proactively identifying local capacity bottlenecks before the branch-and-bound process.
    \item \textbf{Incompatible pair preprocessing.} We construct a conflict graph based on time windows and capacity constraints. For any pair of customers $i$ and $j$, if serving them on the same route is infeasible in either direction (i.e., $i \to j$ and $j \to i$ are invalid), we introduce the following valid inequality $$\omega_{i}^{k} + \omega_{j}^{k} \le 1, \quad \forall k \in \mathcal{K}, i,j \in \mathcal{C},$$ which explicitly prohibits their assignment to the same vehicle.
\end{itemize}

\subsubsection{Valid inequalities} In order to enhance the linear relaxation of the MP, accelerate the convergence process of BD, and reduce the redundant search space caused by problem symmetry, this section introduces the following valid inequalities.
\begin{itemize}
\item \textbf{Service-routing-platooning coupling inequalities.}
For each vehicle $k\in\mathcal{K}$ and customer $i\in\mathcal{C}$,
let $\mathcal{P}_k(i)$ denote the set of feasible incoming arcs $(p,i)$
through which vehicle $k$ can reach customer $i$.

\begin{proposition}
\label{prop:service-routing-platooning}
For any $k\in\mathcal{K}$, $i\in\mathcal{C}$, and
$F\subseteq\mathcal{P}_k(i)$, the following inequality is valid for the MAVVPP:
\begin{equation}
\sum_{(p,i)\in F} x_{pi}^{k}
+
\sum_{(p,i)\in \mathcal{P}_k(i)\setminus F}
\sum_{l\in\mathcal{L}} y_{pi}^{l}
\geq
\omega_i^{k}.
\label{eq:service-routing-platooning}
\end{equation}
Moreover, for a fractional MP solution
$(\bar{\boldsymbol{x}},\bar{\boldsymbol{y}},\bar{\boldsymbol{\omega}})$,
the minimum left-hand side over all
$F\subseteq\mathcal{P}_k(i)$ is 
\begin{equation}
\sum_{(p,i)\in\mathcal{P}_k(i)}
\min
\left\{
\bar{x}_{pi}^{k},
\sum_{l\in\mathcal{L}}\bar{y}_{pi}^{l}
\right\},
\label{eq:service-routing-platooning-separation}
\end{equation} and is attained by $
F_{ki}^{*}
=
\left\{
(p,i)\in\mathcal{P}_k(i):
\bar{x}_{pi}^{k}
\leq
\sum_{l\in\mathcal{L}}\bar{y}_{pi}^{l}
\right\}$.
\end{proposition}

\begin{proof}
If $\omega_i^k=0$, inequality
\eqref{eq:service-routing-platooning} holds trivially because all
variables on its left-hand side are nonnegative.

Suppose that $\omega_i^k=1$. By constraint (8), vehicle $k$ must
enter customer $i$ through at least one feasible incoming arc
$(p^*,i)\in\mathcal{P}_k(i)$ with $x_{p^*i}^{k}=1$.
If $(p^*,i)\in F$, the first term on the left-hand side of
\eqref{eq:service-routing-platooning} contains
$x_{p^*i}^{k}=1$, and hence the inequality holds.
Otherwise, $(p^*,i)\in\mathcal{P}_k(i)\setminus F$.
Since vehicle $k$ traverses $(p^*,i)$, constraints (9)--(10)
imply that one platoon state is activated on this arc, i.e.,
$\sum_{l\in\mathcal{L}}y_{p^*i}^{l}=1$.
Thus, the second term on the left-hand side is at least one.
Therefore, \eqref{eq:service-routing-platooning} is valid.

For a fractional solution, the membership of each incoming arc
$(p,i)$ in $F$ determines independently whether its contribution
to the left-hand side is $\bar{x}_{pi}^{k}$ or
$\sum_{l\in\mathcal{L}}\bar{y}_{pi}^{l}$.
Hence, the minimum contribution of each arc is
$$\min \left\{ \bar{x}_{pi}^{k}, \sum_{l\in\mathcal{L}}\bar{y}_{pi}^{l} \right\},$$
which is obtained by placing $(p,i)$ in $F$ whenever
$\bar{x}_{pi}^{k}\leq
\sum_{l\in\mathcal{L}}\bar{y}_{pi}^{l}$.
Summing these minimum contributions over all feasible incoming
arcs yields \eqref{eq:service-routing-platooning-separation}.
\end{proof}

\item \textbf{Route-ordering symmetry breaking.} For a homogeneous fleet at depot $d\in D$, vehicles are identical, and permuting the vehicle indices assigned to different routes may generate multiple equivalent solutions. To reduce this redundancy, we impose a canonical ordering on the routes according to their first visited customers. Let $(c_1,c_2,\ldots,c_{|C|})$ denote a fixed ordering of the customers and $(k_1,k_2,\ldots,k_{|\mathcal{K}_d|})$ denote a fixed ordering of the vehicles belonging to depot $d$. For every pair of consecutively indexed vehicles, the cumulative depot-departure decisions satisfy
\begin{equation}
\label{equ:37}
\sum_{q=1}^{p} x_{d c_q}^{k_r}
\ge
\sum_{q=1}^{p} x_{d c_q}^{k_{r+1}},
\quad
\forall d\in D,\;
r=1,\ldots,|\mathcal{K}_d|-1,\;
p=1,\ldots,|C|.
\end{equation}
Inequalities \eqref{equ:37} ensure that, among dispatched vehicles from the same depot, the route assigned to vehicle $k_r$ starts from a customer preceding or equal to the first customer visited by vehicle $k_{r+1}$ in the prescribed customer ordering. Therefore, symmetric solutions obtained solely by exchanging the indices of homogeneous vehicles are eliminated. Moreover, when $p=|C|$, inequalities \eqref{equ:37} reduce to the vehicle activation precedence condition, ensuring that vehicle $k_{r+1}$ cannot be dispatched unless vehicle $k_r$ is also dispatched.
\item \textbf{Time windows tightening inequalities.} Inequalities \eqref{equ:40} ensure that if vehicle $k$ traverses arc $(i, j)$, the earliest possible completion time of node operation at $i$, plus the travel time on arc $(i, j)$, does not exceed the upper limit of node $j$'s time window. 
\begin{equation}
\label{equ:40}
e_i+d_{ij}/v+h_i-M(1-x_{ij}^k)\leq l_j,\quad \forall k\in \mathcal{K},i\in \mathcal{V}_s,j\in \mathcal{V}_t
\end{equation}
\item \textbf{2-cycle subtour elimination.} These constraints aim to ensure that no single vehicle can traverse the route between any two customers in both directions ($i \rightarrow j \rightarrow i$). To prevent such back-and-forth travel, we introduce inequalities \eqref{equ:36} subtour elimination constraint for each vehicle: 
\begin{equation}
\label{equ:36}
x^{k}_{ij}+x_{ji}^k\leq 1, \quad \forall i,j\in \mathcal{C}, k \in\mathcal{K}
\end{equation}
\item \textbf{Route connectivity inequalities.} Inequalities \eqref{equ:39} ensure route connectivity by linking intermediate traversals to depot departures. Specifically, it requires that if vehicle $k$ traverses any arc $(i, j)$ within the network, it must have initially departed from one of the depots. 
\begin{equation}
\label{equ:39}
    x^{k}_{ij}\leq \sum_{d\in \mathcal{D}}\sum_{p\in \mathcal{C}} x^{k}_{dp} \quad \forall i \in \mathcal{C}, j \in \mathcal{V}_t, k \in \mathcal{K}
\end{equation}

\item \textbf{Demand bounding inequalities.} 
Inequalities \eqref{equ:41} and \eqref{equ:42} stipulate that for any vehicle $k$, the aggregate of the delivery or pickup demands of all customers it is responsible for serving (selected by $\omega_i^k$) cannot exceed the maximum capacity $Q$. 
\begin{equation}
\label{equ:41}
\sum_{i\in \mathcal{C}} \omega_i^k q_i^+\leq Q,\quad \forall k\in \mathcal{K}
\end{equation}
\begin{equation}
\label{equ:42}
\sum_{i\in \mathcal{C}} \omega_i^k q_i^-\leq Q,\quad \forall k\in \mathcal{K}
\end{equation}
\item \textbf{Minimum fleet size inequalities.}
We derive a valid inequality based on the aggregate demand of the network. Let $N_{\min}$ denote the theoretical minimum number of vehicles required to service all customers, determined solely by capacity constraints. This value is given by the maximum between the number of vehicles required to handle the total delivery demands and that to the total pickup demands: 
\begin{equation*}
N_{\min} = \max \left\{ \left\lceil \frac{\sum_{i \in C} q_i^+}{Q} \right\rceil, \left\lceil \frac{\sum_{i \in C} q_i^-}{Q} \right\rceil \right\}.
\end{equation*} 
To enforce this capacity requirement within the multi-depot framework, inequalities \eqref{equ:43} impose a global constraint on the total vehicle outflow from all depots. Specifically, the number of vehicles departing from any depot $d \in D$ to any first customer $j \in C$ must satisfy 
\begin{equation} 
\label{equ:43}
\sum_{d \in D} \sum_{k \in \mathcal{K}_d} \sum_{j \in C} x^{k}_{dj} \ge N_{\min}.\end{equation} This inequality ensures that the active fleet size across the entire network is sufficient to meet the total demand, thereby cutting off fractional solutions with insufficient capacity in the MP.
\end{itemize}

\subsubsection{Warm start}
\label{Warm start}
To further improve the search efficiency of the algorithm, a heuristic warm-start strategy is incorporated into the enhanced BD framework. Before the MP is solved for the first time, a feasible solution to the original problem is constructed and used to initialize the MP.

Specifically, the two-phase constructive heuristic used for ALNS initialization in Section \ref{ssec:Initial solution generation} is employed to generate an initial solution $S^0$. The procedure first assigns customers to depots by jointly considering spatial proximity, platooning potential, and time-window compatibility, and then progressively constructs vehicle routes subject to vehicle-capacity and time-window constraints. Once $S^0$ is obtained, its feasibility is fully verified and the solution is mapped to the initial values $(x^0,\omega^0,y^0)$ of the routing, customer-service, and platooning decisions in the MP. Since $S^0$ is feasible for the original problem, its objective value $
UB^0 = Z(S^0)$ provides an initial feasible upper bound for the enhanced BD algorithm. Meanwhile, the corresponding decision values $(x^0,\omega^0,y^0)$ are used to initialize the MP. This allows the solver to obtain a feasible incumbent at the beginning of the search and exploit the resulting upper bound to prune branch-and-bound nodes that cannot yield a better solution.

\section{Platooning-enhanced ALNS}
\label{sec:Platooning-enhanced ALNS}
ALNS was proposed by \cite{Ropke2006455472} and has been extensively used in solving the VRP and its variants (\citealp{Mancini2016100112, Ma2026677700}). However, the classical ALNS has limitations in solving multi-depot problems with platooning constraints: The destroy and repair operators fail to utilize the spatiotemporal synchronization characteristics of vehicle platooning, making it difficult for the algorithm to effectively explore the feasible solution space of the formation during the search process, and the solution quality is difficult to meet practical needs. Consequently, a platooning-enhanced ALNS is proposed for platooning enhancement. By considering formation design at three levels, namely initial solution construction, destroy operator, and repair operator, the algorithm can ensure the feasibility of the path while minimizing the routing cost. This section describes the representation of solutions (Section \ref{Solution representation}), the generation of initial solutions (Section \ref{ssec:Initial solution generation}), and the design of destroy operators (Section \ref{Destroy operators}) and repair operators (Section \ref{Repair operators}), respectively.

\subsection{Solution representation}
\label{Solution representation}
An augmented route sequence is used to describe both vehicle routing and platooning operations. A complete solution $S$ consists of a set of vehicle routes. For vehicle $k$, each visit to node $i$, followed by its immediate successor $j$, is represented by a quadruple $[i,\chi^k_i,t_i^k, \kappa^k_{ij}]$, where $i$ denotes the visited node and $j$ is the immediate successor node in the route; $\chi^k_i \in \{0,1\}$ is an action indicator, with $\chi^k_i=1$ indicating that vehicle $k$ performs the pickup and delivery service at customer $i$, and $\chi^k_i=0$ indicating a non-service visit used only for platoon coupling or decoupling. The variable $t_i^k$ records the synchronized arrival time of vehicle $k$ at node $i$. For every customer visit, regardless of the value of $\chi^k_i$, the vehicle must satisfy the customer time window and participate in the integrated node operation of duration $h_i$; only visits with $\chi^k_i=1$ induce pickup and delivery load changes. Finally, $\kappa^k_{ij}$ denotes the set of other vehicles that travel synchronously with vehicle $k$ on the subsequent directed arc $(i,j)$. Accordingly, the platoon size on arc $(i,j)$ is determined from the synchronized vehicles sharing that arc rather than being stored as an independent route attribute. This representation explicitly distinguishes service and non-service visits while retaining the information required to evaluate vehicle loads, temporal synchronization, platoon formation, and the corresponding arc-level energy cost.

\subsection{Initial solution generation}
\label{ssec:Initial solution generation}
To generate high-quality feasible solutions at the initial solving stage and accelerate algorithm convergence, we propose a two-phase constructive heuristic of "clustering first, routing second" based on multi-dimensional attraction factors. Algorithm \ref{alg:initial-solution-generation} presents the pseudocode for the initial solution generation. In the first phase, the algorithm decomposes the multi-depot problem into several independent single-depot subproblems by defining a comprehensive attraction factor $F_{id}=\psi_1 A_{id}^{dist}+\psi_2 A_{id}^{plat}+\psi_3 A_{id}^{time}$, where
$\psi_1, \psi_2, \psi_3 \geq 0$ are weighting coefficients satisfying $\psi_1+\psi_2+ \psi_3 = 1$ that balance the relative importance of spatial proximity, platooning potential, and time windows urgency, respectively, and each normalized indicator $A_{id}^{(\cdot)}\in [0,1]$ is defined as follows:
\begin{itemize}
    \item \textbf{Spatial proximity.} $A_{id}^{dist}=(\max_{k\in \mathcal{D}} \{d_{ik}\}-d_{id})/(\max_{k\in\mathcal{D}}\{{d_{ik}\}}-\min_{k\in\mathcal{D}} \{d_{ik}\})$, which quantifies the location compactness between customer $i$ and depot $d$.
    \item \textbf{MV platooning potential.} $A_{id}^{plat} = \max_{j \in C \setminus \{i\}} \left( 1 - \frac{d_{ij}}{d_{di} + d_{dj}} \right)$, which 
    quantifies the potential route overlap between customer $i$ and another unserved customer $j$ when dispatched from depot $d$. By incorporating the relative detour distance $d_{ij}$ as a penalty factor, this metric systematically steers the assignment mechanism toward configurations with higher platooning potential.
    \item \textbf{Time windows urgency.} $A_{id}^{time}=(l_i-(e_d+d_{id}/v))/(l_i-e_i)$, which measures the matching degree between the customer’s time windows and the reachability from the depot.
\end{itemize}
The algorithm iterates over all customers, assigns each customer to the optimal depot according to the principle of maximizing $F_{id}$, and thus obtains customer subsets corresponding to each depot.

\begin{figure}[pos=!htbp]
    \centering
    \includegraphics[width=\textwidth]{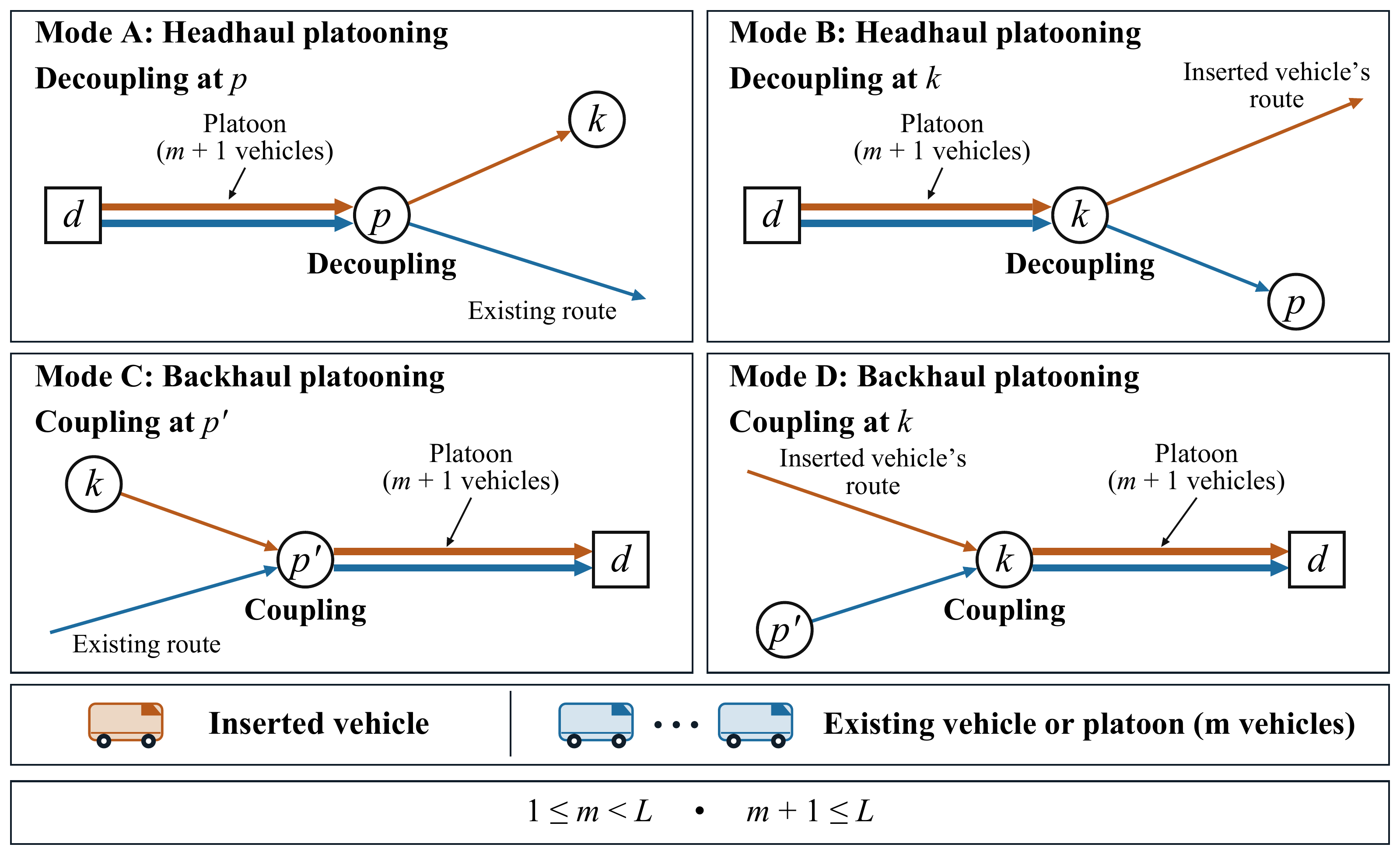}
    \caption{Illustration of the platooning synergy modes.
    Mode A: Headhaul platooning with decoupling at node $p$.
    Mode B: Headhaul platooning with decoupling at customer $k$.
    Mode C: Backhaul platooning with coupling at node $p'$.
    Mode D: Backhaul platooning with coupling at customer $k$.
    The inserted vehicle joins an existing vehicle or platoon of
    $m$ vehicles on the shared segment, forming a platoon of
    $m+1$ vehicles subject to $m+1\leq L$.}
    \label{fig:platooning-synergy-modes}
\end{figure}

The second stage is greedy platoon routing. For the customer subset of each depot, the algorithm sequentially selects a customer $k$ from the unserved list for insertion. On the one hand, it evaluates the basic insertion cost increment $\Delta C_{ijk}=d_{ik}+d_{kj}-d_{ij}$ of inserting $k$ between every pair of adjacent nodes $(i, j)$ in the existing routes. It then executes two feasibility checks: calculating the load to satisfy the simultaneous pickup and delivery constraint $\delta_{ij}^k \le Q$, and ensuring that the arrival times at all nodes after insertion satisfy the time windows constraint $a_i^k \le l_i$. On the other hand, it evaluates the energy cost $C_k^{new}$ of assigning a new vehicle to customer $k$. To maximize synergistic benefits, headhaul and backhaul platooning feasibility checks are conducted in parallel during assignment evaluation. In the following analysis, we define the existing vehicle as the vehicle operating on a previously established route, and the inserted vehicle as the newly dispatched vehicle designated to serve customer $k$. These four platooning synergy modes are intuitively illustrated in Figure \ref{fig:platooning-synergy-modes} and detailed as follows:
\begin{enumerate}
    \item \textbf{Headhaul platooning feasibility check}: For customer $k$, the existing routes are searched to identify the nearest node $p$, which serves as a spatial reference for the platooning. Based on the actual splitting location, two headhaul synergy modes are evaluated:
    \begin{itemize}
        \item \textbf{Mode A (Decoupling at node $p$).} Two vehicles travel in platoon from the depot to node $p$, where the existing vehicle performs the customer service as part of the integrated node operation. Upon completion of the node operation, the platoon splits; the existing vehicle continues along its route, while the inserted vehicle travels independently to customer $k$.
        \item \textbf{Mode B (Decoupling at node $k$).} Two vehicles travel in platoon from the depot to node $k$, where the inserted vehicle performs the customer service. Upon completion of the integrated node operation, the platoon splits; the inserted vehicle continues its route, while the existing vehicle travels independently to node $p$.
    \end{itemize}
    \item \textbf{Backhaul platooning feasibility check}: Similarly, the latter segments of existing routes are searched to locate the node closest to customer $k$, denoted as $p'$. Depending on the actual coupling location, two backhaul synergy modes are evaluated:
    \begin{itemize}
        \item \textbf{Mode C (Coupling at node $p'$).} After completing its service at customer $k$, the inserted vehicle travels independently to node $p'$ and synchronizes with the existing vehicle there. Upon completion of the integrated node operation at $p'$, the vehicles dock and return to the depot in a platoon.
        \item \textbf{Mode D (Coupling at node $k$).} After completing its scheduled services, the existing vehicle travels independently to customer $k$ and synchronizes with the inserted vehicle. Upon completion of the integrated node operation at $k$, the vehicles dock and return to the depot in a platoon.
    \end{itemize}
\end{enumerate}

For each candidate node on an existing route, four alternative platooning modes are considered according to whether platooning occurs on the headhaul or backhaul segment and whether coupling/decoupling takes place at an existing-route node or at customer $k$. Following the evaluation of the four platooning modes, the algorithm retains the mode that provides the largest platooning saving. Specifically, for each existing route and each eligible intermediate node, Modes A–D are evaluated as alternative platooning strategies. Let 
$S^{dock}_k$ denote the maximum platooning saving obtained for customer $k$. The adjusted cost of dispatching a new vehicle is then defined as 
$$\Delta C^{adj}_k=C^{new}_k-\max \{0, S^{dock}_k \}.$$ The minimum feasible insertion cost $\Delta C_k^{ins}$ is subsequently compared with $\Delta C_k^{adj}$. If $\Delta C_k^{ins}\leq \Delta C_k^{adj}$, customer $k$ is inserted into the best position of an existing route. Otherwise, a new vehicle is dispatched, and the identified platooning strategy is adopted when $S^{dock}_k>0$. This process iterates until all customers are assigned.
\begin{algorithm}[htbp]
\caption{Two-phase constructive heuristic for initial solution generation}
\label{alg:initial-solution-generation}
\begin{algorithmic}[1]
\State \textbf{Input:} Customer set $C$, depot set $D$, and related parameters
\State \textbf{Output:} Initial solution $S_0$ with routes $\mathcal{R}$

\Statex \textit{// Phase 1: Customer assignment}
\For{each customer $i\in C$}
    \State Compute $F_{id}$ for all $d\in D$
    \State Assign $i$ to $d^*=\arg\max_{d\in D}F_{id}$
\EndFor
\State Let $C_d$ contain the customers assigned to depot $d$

\Statex \textit{// Phase 2: Route construction}
\State $\mathcal{R}\gets\emptyset$
\For{each depot $d\in D$}
    \State $\mathcal{R}_d\gets\emptyset$
    \While{$C_d\neq\emptyset$}
        \State Select an unserved customer $k\in C_d$
        \State $\Delta C_k^{ins}\gets\infty$
        \For{each feasible insertion position $(r,i,j)$ in $\mathcal{R}_d$}
            \State $\Delta C_{ijk}\gets d_{ik}+d_{kj}-d_{ij}$
            \If{$\Delta C_{ijk}<\Delta C_k^{ins}$}
                \State Update $\Delta C_k^{ins}$ and record the insertion position
            \EndIf
        \EndFor

        \State Compute the new-vehicle cost $C_k^{new}$; set $S_k^{dock}\gets0$
        \For{each route $r\in\mathcal{R}_d$ and eligible node $p\in r$}
            \State Evaluate Modes A--D and update the best saving $S_k^{dock}$ and strategy
        \EndFor

        \If{$\Delta C_k^{ins}\leq C_k^{new}-\max\{0,S_k^{dock}\}$}
            \State Insert $k$ at the recorded position
        \Else
            \State Dispatch a new vehicle; apply the identified best strategy if $S_k^{dock}>0$
        \EndIf
        \State $C_d\gets C_d\setminus\{k\}$
    \EndWhile
    \State $\mathcal{R}\gets\mathcal{R}\cup\mathcal{R}_d$
\EndFor
\State \Return $S_0\gets\mathcal{R}$
\end{algorithmic}
\end{algorithm}

\subsection{Destroy operators}
\label{Destroy operators}
The destroy operator is an important diversification mechanism in the ALNS framework. The proposed ALNS employs six destroy operators, combining general routing operators with operators specifically designed to exploit the characteristics of variable platooning. During destruction, only service customers are transferred to the unserved set; non-service visits introduced solely for coupling or decoupling are not treated as unserved customers and are removed when they no longer support a valid platoon structure.

Following the common ALNS practice of varying the destruction
intensity with the instance size \citep{Ropke2006455472}, let $q$ denote the target number of service customers to be
removed in the current iteration. It is sampled uniformly from
the integer set $\{q_{\min},\ldots,q_{\max}\}$, where $
q_{\min}
=
\min\left\{
|\mathcal C|,
\max\left\{q_0,
\left\lceil\rho_{\min}|\mathcal C|\right\rceil
\right\}
\right\}$, $
q_{\max}
=
\min\left\{
|\mathcal C|,
\max\left\{q_{\min},
\left\lceil\rho_{\max}|\mathcal C|\right\rceil
\right\}
\right\}$. Here, $q_0$ is the minimum removal number, while
$\rho_{\min}$ and $\rho_{\max}$ specify the minimum and maximum
destruction ratios, respectively. Each destroy operator uses $q$ as its target removal size. For sub-route removal, the actual number removed is limited by the number of service customers on the selected route. The parameter values are reported in Section~\ref{ssec:Instance generation}.

\begin{itemize}
    \item \textbf{Random removal.} Randomly select several customers from the current solution for removal. This operator leverages unbiased random perturbation to prevent the algorithm from over-relying on heuristic rules and getting trapped in local search.
    \item \textbf{Worst removal.} Calculate the removal gain $\Delta C_i=C(S)-C(S\setminus \{i\})$ for each customer $i$; this value corresponds to the cost reduction after removing the customer. This operator removes the top $q$ high-cost customers that exert the largest negative impact on the objective function value (i.e., those causing the longest detours).
    \item \textbf{Platoon-aware Shaw removal.} This operator extends the classical Shaw removal by incorporating the platooning potential defined in Section~\ref{ssec:Initial solution generation}. For customers $i$ and $j$, the platoon-aware Shaw relatedness is defined as
    \begin{equation*}
    R_{ij}^{P}
    =\theta_1\frac{d_{ij}}{D_{\max}}
    +\theta_2\frac{|m_i-m_j|}{T}
    +\theta_3\frac{|q_i^{+}-q_j^{+}|+|q_i^{-}-q_j^{-}|}{Q}
    +\theta_4(1-A_{ij}^{\mathrm{plat}}),
    \end{equation*}
    where $m_i=(e_i+l_i)/2$ is the midpoint of customer $i$'s time window. The platooning compatibility score $A_{ij}^{\mathrm{plat}}$ reflects spatial proximity, time-window overlap, and the customers' current service depots. The four weights balance these components, and customers with smaller relatedness values are preferentially removed together.
    \item \textbf{Sub-route removal.} Randomly select a route, then randomly designate a start and end node within it, and remove the continuous segment of customers in this interval. 
    \item \textbf{Platoon break removal.} This operator explicitly disrupts existing platooning relationships. Based on the platoon-partner information $\kappa_{ij}^{k}$, service customers associated with active platooning arcs, i.e., those for which $\kappa_{ij}^{k}\neq\emptyset$, are first identified. The operator randomly selects up to $q$ such customers and removes them from their current routes. This structural decoupling breaks existing platooning relationships and allows the subsequent repair process to explore alternative vehicle formations. If fewer than $q$ platoon-related customers are available, the remaining customers are selected using random removal.
    \item \textbf{Platoon-collapse removal.}
    The platoon-break operator locally disrupts individual platoon-related customers, whereas the platoon-collapse operator targets a larger platooning structure. The operator first identifies the shared arcs in the current solution and evaluates the energy savings contributed by these arcs. A shared arc with a relatively large platooning saving is selected as the target structure. For each vehicle participating in this shared arc, service customers located within a route-neighborhood radius $r_{\mathrm{pc}}$ of the platooning structure are included in the candidate removal set. Customers are then removed from this set, subject to the target removal size $q$. By jointly destroying the local routing and platooning structure, this operator enables the subsequent repair process to reconsider the corresponding routes, coupling/decoupling locations, and platoon formation.

\end{itemize}

\subsection{Repair operators}
\label{Repair operators}
The repair operator seeks to re-insert each customer from the unserved list into current routes one by one, restoring a feasible solution while satisfying problem constraints. For the MAVVPP, we propose five repair operators that actively guide the formation of vehicle platoons.
\begin{itemize}
    \item \textbf{Random repair.} This operator randomly selects an unserved customer and attempts to insert it into any feasible position on the selected vehicle route.
    \item \textbf{Greedy repair.} This operator adheres to the minimum incremental cost principle. In each iteration, it iterates over all unserved customers and feasible insertion positions, computing the insertion cost increment $\Delta C_{ijk}$. The algorithm selects the customer-position pair that induces the smallest cost increase for insertion.
    \item \textbf{Regret-2 repair.} To mitigate the myopic effect of greedy algorithms, this regret operator adopts a forward-looking strategy. For each unserved customer, the algorithm calculates the cost difference between its best and second-best insertion positions (referred to as the regret value). Formally, let $C_i^1$ and $C_i^2$ denote the lowest and second-lowest insertion costs for customer $i$, respectively. The regret value is calculated as $Regret_i = C_i^2 - C_i^1$. The rationale is that if the customer with the largest regret value is not prioritized for insertion at present, a substantial additional cost will inevitably be incurred when integrating it into the solution later. Thus, in each iteration, the algorithm prioritizes repairing the customer with the largest regret value.
    \item \textbf{Platoon-guided greedy repair.}
    This operator extends the greedy repair by explicitly considering the energy-saving effect of platooning. For each feasible insertion of customer $k$ between two consecutive nodes $(i,j)$, the platoon-aware insertion cost is calculated as
    $$\Delta C_{ijk}^{P} = C_{ijk}^{\mathrm{after}}
    - C^{\mathrm{current}},$$ where $C^{\mathrm{current}}$ is the total energy cost of the current solution, and $C_{ijk}^{\mathrm{after}}$ is the total energy cost after the insertion, accounting for the resulting changes in vehicle routes and platoon sizes. Candidate insertions with smaller $\Delta C_{ijk}^{P}$ are preferred, and the best candidates are further checked for cross-route time synchronization before insertion.

    \item \textbf{Platoon-guided regret repair.} This operator incorporates the above platoon-aware energy-cost measure into the Regret-2 mechanism. Let $C_{i,P}^1$ and $C_{i,P}^2$ denote the lowest and second-lowest feasible platoon-aware insertion costs for customer $i$. The corresponding regret value is $$Regret_i^{P} = C_{i,P}^2-C_{i,P}^1.$$ The customer with the largest $Regret_i^{P}$ is prioritized, and its best candidate insertion is screened for cross-route time synchronization before execution.
\end{itemize}

\subsection{Paired-arc platoon alignment local search}
\label{subsec:paired-arc-local-search}

To further exploit platooning opportunities after the destroy-and-repair procedure, we design a paired-arc platoon alignment local search. The basic idea is to adjust the local route of one vehicle so that it shares an existing directed arc with another vehicle, thereby creating a new platooning opportunity. Specifically, the algorithm examines directed arcs $(i,j)$ that are currently traversed by a vehicle and whose platoon size has not reached the maximum allowable value. For each such arc, candidate insertion positions are considered on the routes of other vehicles. Let $(u,v)$ denote two consecutive nodes on a target route. If nodes $i$ and $j$ are inserted consecutively between $u$ and $v$, the additional travel distance is $
\Delta d_{uv}^{ij} = d_{ui}+d_{ij}+d_{jv}-d_{uv}$. Insertion positions with relatively small detour costs and compatible timing are prioritized for further evaluation.

For a candidate move, nodes $i$ and $j$ are inserted into the target route in the same order as the selected arc and are treated as non-service visits, i.e., $\chi_i^k=\chi_j^k=0$. If the two vehicles can be synchronized at node $i$, they can travel in platoon along arc $(i,j)$ and separate at node $j$. The resulting solution is then checked against the time-window, vehicle-capacity, synchronization, and maximum-platoon-size constraints, and its total energy cost is recalculated. A candidate move is accepted only when the platooning benefit offsets the additional detour and leads to a reduction in the total system energy cost. If multiple feasible moves are available, the one yielding the largest reduction in total energy cost is selected.

\subsection{Solution acceptance criterion and operator weight update}
In order to achieve an effective balance between global exploration and local exploitation in the solution space, the acceptance criterion of the ALNS algorithm and the adaptive update mechanism of operator weights are as follows:
\begin{itemize}
    \item \textbf{Solution acceptance criterion}: At each iteration, a newly generated solution $S'$ is accepted if it improves the current solution $S$ (i.e., $C(S') < C(S)$). If $S'$ is worse than $S$, it is accepted with a probability of $p = e^{-(C(S') - C(S))/T}$. The initial temperature is set to $T_0=\max\{0.1,0.05\max(C(S_0),1)\}$, where $C(S_0)$ is the initial solution cost. The temperature is reduced after each iteration toward a minimum of 0.1. Each run performs 2,000 iterations; after 200 iterations without an improvement to the best solution, the search resumes from that solution and the temperature is reheated to at least $0.5T_0$.
    \item \textbf{Operators weight update}: The algorithm dynamically selects destroy and repair operators using a roulette wheel mechanism based on their historical performance. To prioritize the more effective operators, and according to \cite{Sun2025103337}, we evaluate their performance in each iteration and assign scores classified into four levels:
    \begin{enumerate}
    \item $\varepsilon_1 = 1.5$: Find a new global best solution.
    \item $\varepsilon_2 = 1.2$: Find a better solution instead of the global best solution.
    \item $\varepsilon_3 = 0.8$: Find a non-improving solution that is accepted by the acceptance criterion.
    \item $\varepsilon_4 = 0.1$: Find a non-improving solution that is rejected by the acceptance criterion.
    \end{enumerate}
\end{itemize}

\section{Numerical experiments}
\label{sec:Numerical experiments}
This section presents computational experiments to evaluate the performance of the proposed model and algorithms. Section \ref{ssec:Instance generation} details the generation procedure for new instances and analyzes algorithmic performance. Specifically, Section~\ref{ssec:Performance of the enhanced Benders decomposition algorithm} benchmarks the enhanced BD algorithm against Gurobi, and Section \ref{ssec:Performance evaluation of the proposed strategies} evaluates the performance of the proposed strategies. Section \ref{ssec:Performance of the platooning-enhanced ALNS} compares ALNS with the enhanced BD on small- and medium-scale instances, while Section~\ref{ssec:Stability analysis of the platooning-enhanced ALNS} assesses ALNS stability on large-scale instances. Finally, Section \ref{Sensitivity analysis of the platooning saving coefficient} provides a sensitivity analysis to derive managerial insights. The mathematical model and the algorithms were implemented in Python, with Gurobi 12.0.1 adopted as the solver. The numerical experiments were conducted on a PC equipped with an Intel(R) Core(TM) i7-14700 KF (3.40 GHz) processor and 64 GB RAM. To ensure a fair comparison and practical feasibility, a maximum computational time limit of 7200 seconds was imposed for all exact solution approaches (i.e., Gurobi and the enhanced BD algorithm).

\subsection{New instance generation and performance analysis}
\label{ssec:Instance generation}
To the best of our knowledge, no benchmark instances are currently available for the MAVVPP. 
We therefore construct a new benchmark set based on the well-known Solomon VRPTW instances, 
which comprise three representative spatial distributions: clustered (C-type), random (R-type), 
and random-clustered (RC-type). For each original 100-customer Solomon instance, the coordinates, delivery demands, time windows, and service times of the selected customers are retained. To better represent travel in urban grid networks, the distance between any two nodes $i$ and $j$ is calculated via the Manhattan metric.

To adapt the original single-depot Solomon instances to the multi-depot MAVVPP, the original Solomon 
depot is retained, while additional depot locations are selected from existing Solomon customer sites. 
Customers whose locations are used as additional depots are removed from the customer candidate set, 
and the additional depots inherit the operating time horizon of the original depot. The number of depots increases with the problem scale according to
\begin{equation}
|\mathcal{D}|=
\begin{cases}
1, & N\in\{10,15\},\\
2, & N\in\{20,25,30\},\\
3, & N\geq 35.
\end{cases}
\end{equation}

The original Solomon demand is treated as the delivery demand $q_i^{+}$. 
For each original 100-customer Solomon instance (e.g., C101, C102, R101, or RC101), 
the 100 original delivery-demand values are randomly shuffled once using a fixed random seed 
and then reassigned to the same 100 customers as their pickup demands $q_i^{-}$. For each Solomon instance, customer subsets of different sizes are extracted from the original 
100-customer dataset by considering spatial distribution and time-window compatibility. This procedure preserves the characteristics of the original Solomon data while 
providing meaningful opportunities for vehicle platooning.

The complete benchmark library is generated from all 56 original Solomon instances across ten problem 
scales, resulting in 560 instances in total. The customer scales are 
$N\in\{10,15,20,25,30,35,40,50,60,70\}$. 
Each generated instance retains the identifier of its original Solomon instance and is further labeled 
by its customer scale and depot number; for example, C101-N30D2 denotes an instance derived from 
Solomon C101 with 30 customers and two depots. To further evaluate the stability of the platooning-enhanced ALNS algorithm on large-scale instances, in addition to the Solomon-based benchmark library described above, we construct a large-scale test set based on the 200-customer Gehring--Homberger VRPTW instances. For each of the C-, R-, and RC-type spatial distributions, the first two instances from both type~1 and type~2 are selected, yielding 12 instances in total. From each parent instance, nested customer subsets of sizes $N\in\{60,80,100,120,140,160\}$ are extracted according to a predetermined customer ordering. The coordinates, delivery demands, time windows, and service times of the selected customers are retained. The Manhattan metric and the same three-depot construction procedure are adopted, with the original depot retained and two customer locations used as additional depots. To prevent the different capacity settings in the original Homberger instances from confounding the stability comparison, the vehicle capacity is standardized to $Q=200$ for all generated instances. Pickup demands are generated using the same procedure as that adopted for the preceding Solomon-based instances. This procedure produces 72 large-scale instances in total. For example, C1\_2\_1-N160D3 denotes an instance derived from C1\_2\_1 with 160 customers and three depots. The stability and sensitivity analyses reported below use the 18 instances derived from C1\_2\_1, R1\_2\_1, and RC1\_2\_1 across the six customer scales.

For the proposed ALNS algorithm, the parameters were calibrated based on preliminary tests on the instance with 50 customers. Regarding the initial solution generation, the weighting coefficients for the attraction factor are set to $\psi_1 = 0.4$, $\psi_2 = 0.3$, and $\psi_3 = 0.3$. For the destroy operators, the destruction ratios are set to
$\rho_{\min}=0.10$ and $\rho_{\max}=0.20$, with a minimum removal number of $q_0=2$. The integer removal size $q$ is selected according to the rule specified in Section~\ref{Destroy operators}. The route-neighborhood radius used by platoon-collapse removal is set to $r_{\mathrm{pc}}=2$. Finally, the weights of the four components in the platoon-aware Shaw relatedness measure are set to $\theta_1=0.375$, $\theta_2=0.225$, $\theta_3=0.150$, and $\theta_4=0.250$. For ALNS experiments reported below, each instance is solved independently 15 times under each tested parameter setting. 

\subsubsection{Performance of the enhanced Benders decomposition algorithm}
\label{ssec:Performance of the enhanced Benders decomposition algorithm}

Across the 84 instances, the basic MILP and the enhanced BD obtain feasible solutions for 70 and 84 instances, respectively. The enhanced BD solves 70 instances to optimality, compared with 50 for the basic MILP. Among the 50 instances solved to optimality by both methods, the enhanced BD is faster in 49 cases. Detailed results are reported in Tables~S1--S3 of the supplementary material.

\subsubsection{Performance evaluation of the acceleration strategies}
\label{ssec:Performance evaluation of the proposed strategies}
To evaluate the contribution of the acceleration strategies proposed in Section \ref{Acceleration strategies} to the improvement of algorithm performance, we conducted comparative experiments on C-, R-, and RC-type instances. Four computational schemes are considered:
\begin{enumerate}
    \item \textbf{Scheme 1 (MILP)}: Directly solving the primal mixed integer linear programming (MILP) model for the MAVVPP using Gurobi.
    \item \textbf{Scheme 2 (Enhanced MILP)}: Solving the primal MILP model augmented with the applicable preprocessing and valid inequalities, still executed directly via Gurobi.
    \item \textbf{Scheme 3 (Basic BD)}: Using a standard BD framework that incorporates only the basic feasibility cuts.
    \item \textbf{Scheme 4 (Enhanced BD)}: The algorithm proposed in Section \ref{sec:Enhanced Benders decomposition}.
\end{enumerate}

The numerical experiments comprise 84 small- and medium-scale instances divided into three types---C, R, and RC---with the number of customers ranging from $N=10$ to $N=40$. The time limit for all schemes is set to 7200 seconds. Tables~S1--S3 in the supplementary material report the results for individual C-, R-, and RC-type instances, respectively. Table~\ref{tab:acceleration-summary} summarizes the results by instance size, with 12 instances in each group. The optimal solution rates follow the reported zero-gap results, whereas ``--'' denotes an unavailable value. Average computation times are calculated over all 12 instances in each size group and all 84 instances overall, with runs reaching the time limit recorded as 7200 seconds, including those that fail to obtain a feasible solution. Average gaps are calculated only for instances with valid incumbents and bounds and should therefore be interpreted together with feasible-solution rates. Overall, Schemes 1--4 report optimal solutions for 50, 58, 19, and 70 instances, respectively. Scheme 4 obtains feasible solutions for all 84 instances and achieves the highest optimal solution rate of 83.3\%. Nevertheless, some RC-type instances remain challenging, with the largest reported gap reaching 25.7\%.

The C-type instances are relatively easy to solve. Scheme 4 proves optimality for all 28 instances, whereas Schemes 1--3 solve 22, 23, and 8 instances to optimality, respectively. The R-type instances are more challenging, but Scheme 4 still proves optimality for 25 instances and obtains valid upper bounds for all of them. The RC-type instances are the most difficult: Schemes 1--4 prove optimality for 10, 15, 4, and 17 instances, respectively. Scheme 4 remains the only scheme that obtains feasible solutions for every RC-type instance. For example, for RC202-N30D2, Schemes 1 and 3 fail to obtain a valid upper bound, while Scheme 2 reports a gap of 17.6\% and Scheme 4 reduces it to 5.6\%. Among the 49 instances solved to the same optimum by Schemes 1 and 2, Scheme 2 is faster in 34 cases and has the same reported runtime in one case. The advantages of Scheme 4 are more pronounced: it is faster for all 19 instances solved to optimality by Scheme 3 and for 56 of the 58 instances solved to optimality by Scheme 2. As shown in Table~\ref{tab:acceleration-summary}, at $N=40$, Scheme 4 maintains a feasible-solution rate of 100\% and an optimal solution rate of 50\%, compared with 33.3\% and 8.3\% for Scheme 1, and 50\% and 16.7\% for Scheme 2, respectively. These results demonstrate that decomposition alone does not necessarily improve computational efficiency. The proposed acceleration strategies substantially improve feasible-solution generation and convergence, enabling the enhanced BD to handle more challenging instances.

\begin{table*}[t]
  \centering
  \caption{Performance evaluation of the acceleration strategies by instance size.}
  \label{tab:acceleration-summary}
  \small
  \setlength{\tabcolsep}{4.2pt}
  \renewcommand{\arraystretch}{1.08}

  \begin{tabular*}{\textwidth}{@{\extracolsep{\fill}}lrrrrrr@{}}
    \toprule
    \multirow{2}{*}{Instance}
    & \multicolumn{3}{c}{Scheme 1}
    & \multicolumn{3}{c}{Scheme 2} \\
    \cmidrule(lr){2-4}\cmidrule(lr){5-7}
    & Feas./Opt. (\%) & Time (s) & Gap (\%)
    & Feas./Opt. (\%) & Time (s) & Gap (\%) \\
    \midrule
    N10D1 & 100/100 & 19.1 & 0.0 & 100/100 & 4.2 & 0.0 \\
    N15D1 & 100/100 & 764.5 & 0.0 & 100/100 & 62.5 & 0.0 \\
    N20D2 & 100/75 & 1912.1 & 3.3 & 100/100 & 940.2 & 0.0 \\
    N25D2 & 100/75 & 3676.7 & 3.2 & 100/83.3 & 2304.3 & 0.9 \\
    N30D2 & 83.3/33.3 & 5161.9 & 5.9 & 100/58.3 & 4044.2 & 6.6 \\
    N35D3 & 66.7/25 & 6032.7 & 7.5 & 75/25 & 6191.9 & 7.3 \\
    N40D3 & 33.3/8.3 & 6814.4 & 6.9 & 50/16.7 & 6677.9 & 10.3 \\
    \midrule
    Overall & 83.3/59.5 & 3483.1 & 3.2 & 89.3/69.0 & 2889.3 & 2.9 \\
    \bottomrule
  \end{tabular*}

  \vspace{7pt}

  \begin{tabular*}{\textwidth}{@{\extracolsep{\fill}}lrrrrrr@{}}
    \toprule
    \multirow{2}{*}{Instance}
    & \multicolumn{3}{c}{Scheme 3}
    & \multicolumn{3}{c}{Scheme 4} \\
    \cmidrule(lr){2-4}\cmidrule(lr){5-7}
    & Feas./Opt. (\%) & Time (s) & Gap (\%)
    & Feas./Opt. (\%) & Time (s) & Gap (\%) \\
    \midrule
    N10D1 & 100/100 & 526.9 & 0.0 & 100/100 & 1.9 & 0.0 \\
    N15D1 & 66.7/58.3 & 4883.6 & 0.3 & 100/100 & 15.2 & 0.0 \\
    N20D2 & 0/0 & 7200.0 & -- & 100/100 & 222.7 & 0.0 \\
    N25D2 & 0/0 & 7200.0 & -- & 100/100 & 756.6 & 0.0 \\
    N30D2 & 0/0 & 7200.0 & -- & 100/75 & 2192.6 & 3.5 \\
    N35D3 & 0/0 & 7200.0 & -- & 100/58.3 & 3358.2 & 6.0 \\
    N40D3 & 0/0 & 7200.0 & -- & 100/50 & 4851.7 & 5.8 \\
    \midrule
    Overall & 23.8/22.6 & 5915.8 & 0.1 & 100/83.3 & 1628.4 & 2.2 \\
    \bottomrule
  \end{tabular*}

  \vspace{1mm}
  \begin{minipage}{\textwidth}
    \footnotesize
    \textit{Notes:} Feas./Opt. denotes the feasible-solution and optimal solution rates, respectively. -- indicates that no valid gap is available.
  \end{minipage}
\end{table*}
    
\subsubsection{Performance of the platooning-enhanced ALNS algorithm}
\label{ssec:Performance of the platooning-enhanced ALNS}

Table~\ref{Performance comparison of Benders and ALNS on small- and medium-scale instances} compares the computational efficiency and solution quality of the enhanced BD and the platooning-enhanced ALNS on 60 small- and medium-scale instances. Columns 101, 102, 201, and 202 identify the corresponding parent instances. Computation times are averaged over the four instances in each group, with the ALNS time for each instance first averaged over the independent runs. The instance-level average deviation is calculated as $100(\bar{Z}_i^{\mathrm{ALNS}}-Z_i^{\mathrm{Benders}})/Z_i^{\mathrm{Benders}}$, where $\bar{Z}_i^{\mathrm{ALNS}}$ is the mean ALNS objective and $Z_i^{\mathrm{Benders}}$ is the corresponding Benders objective. The final column reports the arithmetic mean of the four paired deviations. When Benders proves optimality, the deviation is measured against the optimal objective; otherwise, it is measured against the best feasible Benders incumbent. A negative deviation indicates that the mean ALNS objective is lower than this incumbent. Among the 46 instances for which Benders reports proven optimality, ALNS attains the same optimal objective in at least one run for 34 instances, demonstrating its ability to recover optimal solutions across a substantial proportion of the instances with certified benchmarks.

\begin{table}[H]
    \centering
    \caption{Performance comparison of Benders and ALNS on small- and medium-scale instances.}
    \label{Performance comparison of Benders and ALNS on small- and medium-scale instances}
    \small
    \renewcommand{\arraystretch}{1.05}
    \setlength{\tabcolsep}{1.2pt}
    \begin{tabular*}{\textwidth}{@{\extracolsep{\fill}}l *{11}{r}@{}}
        \toprule
        \multirow{3}{*}{\textbf{Instance}} & \multicolumn{5}{c}{\textbf{Benders}} & \multicolumn{1}{c}{\textbf{ALNS}} & \multicolumn{5}{c}{\textbf{Avg. Dev. (\%)}} \\
        \cmidrule(lr){2-6} \cmidrule(lr){7-7} \cmidrule(lr){8-12}
        & \multicolumn{4}{c}{Gap(U-L) (\%)} & \multirow{2}{*}{\shortstack{Avg. Time\\(s)}} & \multirow{2}{*}{\shortstack{Avg. Time\\(s)}} & \multirow{2}{*}{101} & \multirow{2}{*}{102} & \multirow{2}{*}{201} & \multirow{2}{*}{202} & \multirow{2}{*}{Average} \\
        \cmidrule(lr){2-5}
        & 101 & 102 & 201 & 202 & & & & & & & \\
        \midrule
        \multicolumn{12}{l}{\textit{C-type instances}} \\
        C-N20D2 & 0.0 & 0.0 & 0.0 & 0.0 & 14.80 & 1.84 & 0.11$^{*}$ & 0.58$^{*}$ & 2.28$^{*}$ & 0.00$^{*}$ & 0.74 \\
        C-N25D2 & 0.0 & 0.0 & 0.0 & 0.0 & 23.33 & 3.59 & 0.48$^{*}$ & 0.54$^{*}$ & 2.53$^{*}$ & 0.19$^{*}$ & 0.94 \\
        C-N30D2 & 0.0 & 0.0 & 0.0 & 0.0 & 52.55 & 7.21 & 1.32 & 0.25$^{*}$ & 0.24$^{*}$ & 0.60$^{*}$ & 0.60 \\
        C-N35D3 & 0.0 & 0.0 & 0.0 & 0.0 & 634.28 & 10.10 & 1.49 & 0.56$^{*}$ & 0.82$^{*}$ & 1.21$^{*}$ & 1.02 \\
        C-N40D3 & 0.0 & 0.0 & 0.0 & 0.0 & 1851.70 & 13.06 & 3.33 & 0.86$^{*}$ & 1.49 & 2.17$^{*}$ & 1.96 \\
        \midrule
        \multicolumn{12}{l}{\textit{R-type instances}} \\
        R-N20D2 & 0.0 & 0.0 & 0.0 & 0.0 & 83.58 & 3.07 & 0.17$^{*}$ & 0.11$^{*}$ & 0.77$^{*}$ & 0.29$^{*}$ & 0.33 \\
        R-N25D2 & 0.0 & 0.0 & 0.0 & 0.0 & 46.20 & 5.19 & 0.56$^{*}$ & 0.04$^{*}$ & 0.74$^{*}$ & 0.62$^{*}$ & 0.49 \\
        R-N30D2 & 0.0 & 0.0 & 0.0 & 0.0 & 320.93 & 9.15 & 0.19$^{*}$ & 0.73$^{*}$ & 0.83$^{*}$ & 1.57$^{*}$ & 0.83 \\
        R-N35D3 & 0.0 & 0.0 & 0.0 & 8.0 & 2240.40 & 11.65 & 1.08$^{*}$ & 1.56 & 1.31$^{*}$ & 1.64 & 1.40 \\
        R-N40D3 & 0.0 & 0.0 & 2.6 & 7.6 & 5503.45 & 17.33 & 1.25 & 1.21 & 1.09 & 1.00 & 1.14 \\
        \midrule
        \multicolumn{12}{l}{\textit{RC-type instances}} \\
        RC-N20D2 & 0.0 & 0.0 & 0.0 & 0.0 & 569.78 & 2.79 & 0.50 & 0.89 & 1.35$^{*}$ & 1.72 & 1.11 \\
        RC-N25D2 & 0.0 & 0.0 & 0.0 & 0.0 & 2200.28 & 5.20 & 1.35$^{*}$ & 1.25$^{*}$ & 1.93 & 0.87$^{*}$ & 1.35 \\
        RC-N30D2 & 0.0 & 15.1 & 21.3 & 5.6 & 6204.45 & 9.41 & 0.65 & 0.79 & 0.63 & 1.31 & 0.84 \\
        RC-N35D3 & 3.9 & 19.1 & 15.1 & 25.7 & 7200.00 & 11.64 & 0.20 & 1.81 & 1.98 & -10.56 & -1.64 \\
        RC-N40D3 & 11.9 & 14.6 & 16.8 & 15.5 & 7200.00 & 17.53 & -1.25 & 0.57 & 0.68 & -2.10 & -0.52 \\
        \bottomrule
    \end{tabular*}
    \vspace{0.15cm}
    \begin{minipage}{\textwidth}
        \footnotesize
        \textit{Note:} A superscript $*$ indicates that ALNS attains the proven optimal Benders objective in at least one  run.
    \end{minipage}
\end{table}

The computational difficulty of Benders varies noticeably across spatial distributions. All C-type instances are solved to optimality, whereas nonzero gaps first appear for the R-type instances at $N=35$. The RC-type instances become challenging at a smaller scale, and all four instances at $N=35$ and $N=40$ reach the 7200-s time limit without closing their optimality gaps. In contrast, the group-average running time of ALNS remains below 18 s throughout, while the absolute group-average deviation does not exceed 1.96\%. Thus, ALNS achieves substantially shorter computation times while maintaining mean objective values close to the corresponding Benders benchmarks. Moreover, the group-average deviations for RC-N35D3 and RC-N40D3 are $-1.64\%$ and $-0.52\%$, respectively, indicating an average relative advantage for ALNS within these groups. Specifically, the mean ALNS objectives are lower than the Benders incumbents for RC202-N35D3, RC101-N40D3, and RC202-N40D3. These results highlight the complementary roles of the two algorithms: Benders provides optimality certificates and bounds, while ALNS offers computationally efficient solutions and can improve the incumbents obtained by Benders on some instances that remain unsolved to optimality.

\subsubsection{Stability analysis of the platooning-enhanced ALNS algorithm}
\label{ssec:Stability analysis of the platooning-enhanced ALNS}
\begin{figure}[pos=!htbp]
    \centering
    \begin{subfigure}[b]{0.48\textwidth}
        \centering
        \includegraphics[width=\textwidth]{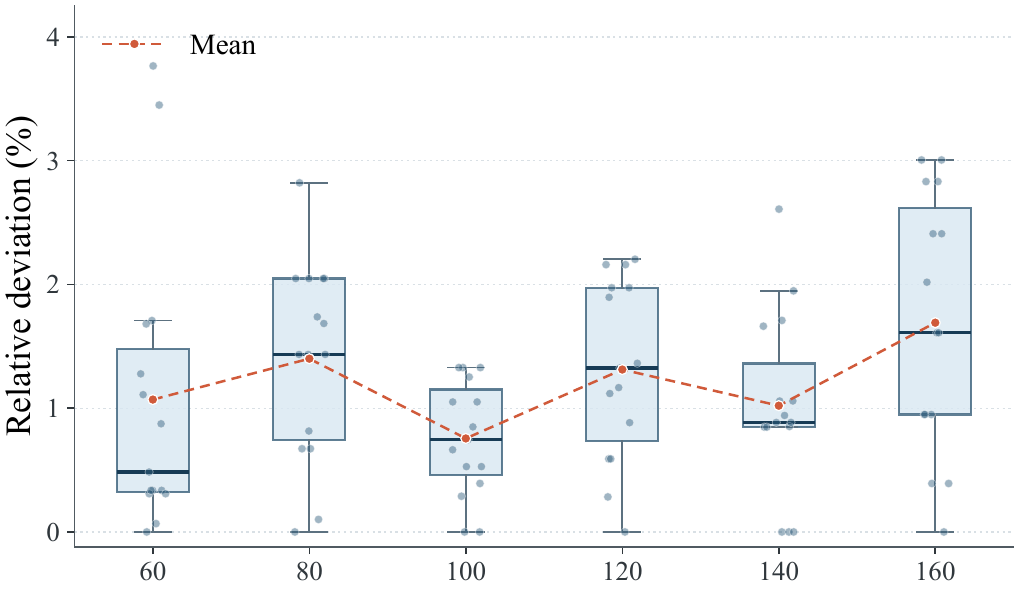}
        \caption{Scenario C}
        \label{fig:c_benefit}
    \end{subfigure}
    \hfill
    \begin{subfigure}[b]{0.48\textwidth}
        \centering
        \includegraphics[width=\textwidth]{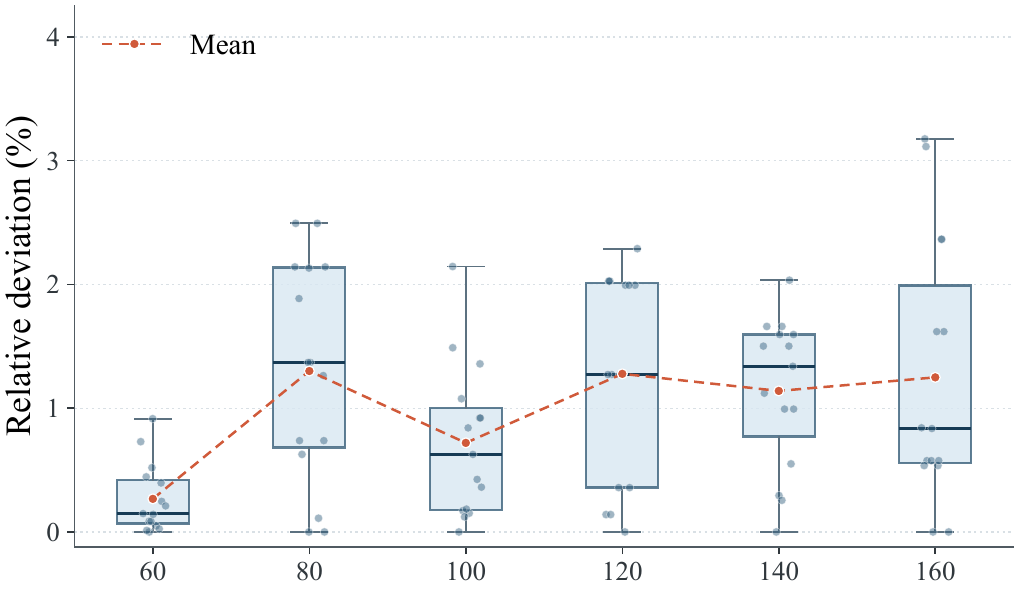}
        \caption{Scenario R}
        \label{figure/R_Benefit.pdf}
    \end{subfigure}

    \vspace{0.5cm}

    \begin{subfigure}[b]{0.48\textwidth}
        \centering
        \includegraphics[width=\textwidth]{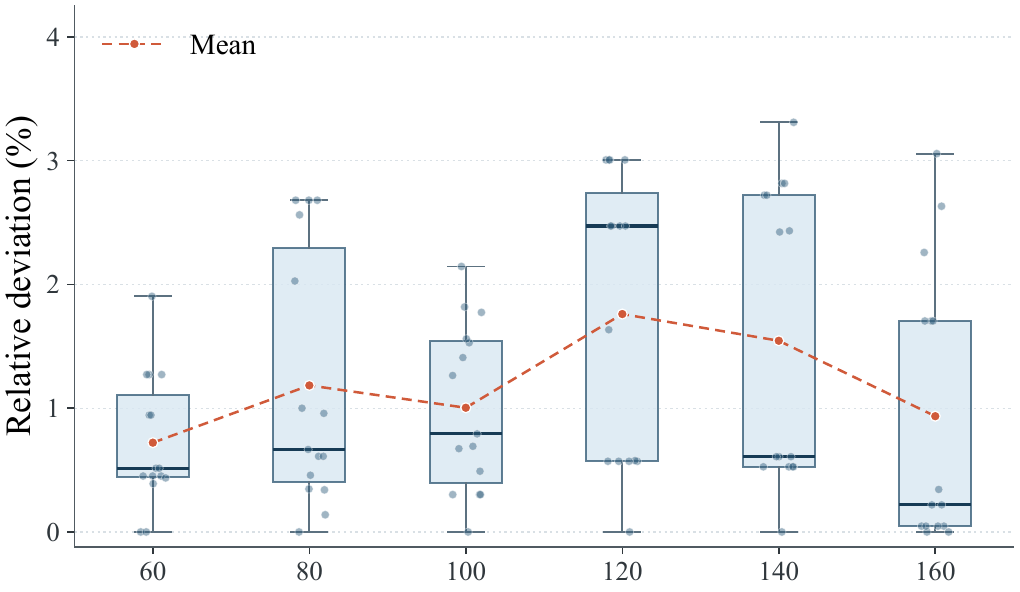}
        \caption{Scenario RC}
        \label{figure/RC_Benefit.pdf}
    \end{subfigure}
    
    \caption{Stability analysis of the ALNS algorithm under different scenarios.}
    \label{Stability analysis of the ALNS algorithm under different scenarios}
\end{figure}

To assess the stability of the proposed platooning-enhanced ALNS algorithm, we consider 18 C-, R-, and RC-type instances, with the number of customers ranging from $N=60$ to $N=160$ and the platooning saving coefficient fixed at $\eta=0.1$. For each instance, the relative percentage deviation (RPD) between the solution obtained in each run and the best solution observed across the independent runs was used as the primary stability measure. The results demonstrate that the algorithm maintains good overall stability across different instance types and sizes. As shown in Figure~\ref{Stability analysis of the ALNS algorithm under different scenarios}, the overall average RPD is 1.13\%, while the maximum RPD across all runs is 3.77\%, observed for C1\_2\_1-N60D3. The C-type instances exhibit an average RPD of 1.21\%, indicating that the solutions remain close to the best observed values despite occasional larger deviations. The R-type instances show the lowest average RPD of 0.99\%, with a maximum of 3.18\% occurring for R1\_2\_1-N160D3. The RC-type instances exhibit a comparable level of stability, with an average RPD of 1.19\% and a maximum of 3.31\% for RC1\_2\_1-N140D3. Although the extent of variation differs across individual instances, all observed deviations remain below 4\%, and 95.56\% of the runs have an RPD no greater than 3\%. Overall, these results indicate that the proposed ALNS algorithm consistently produces solutions close to the best observed values across the tested large-scale MAVVPP instances, demonstrating good stability in solution quality.

\FloatBarrier
\subsection{Sensitivity analysis of the platooning saving coefficient}
\label{Sensitivity analysis of the platooning saving coefficient}
\begin{figure}[pos=!htbp]
\centering
\includegraphics[width = 0.98\textwidth]{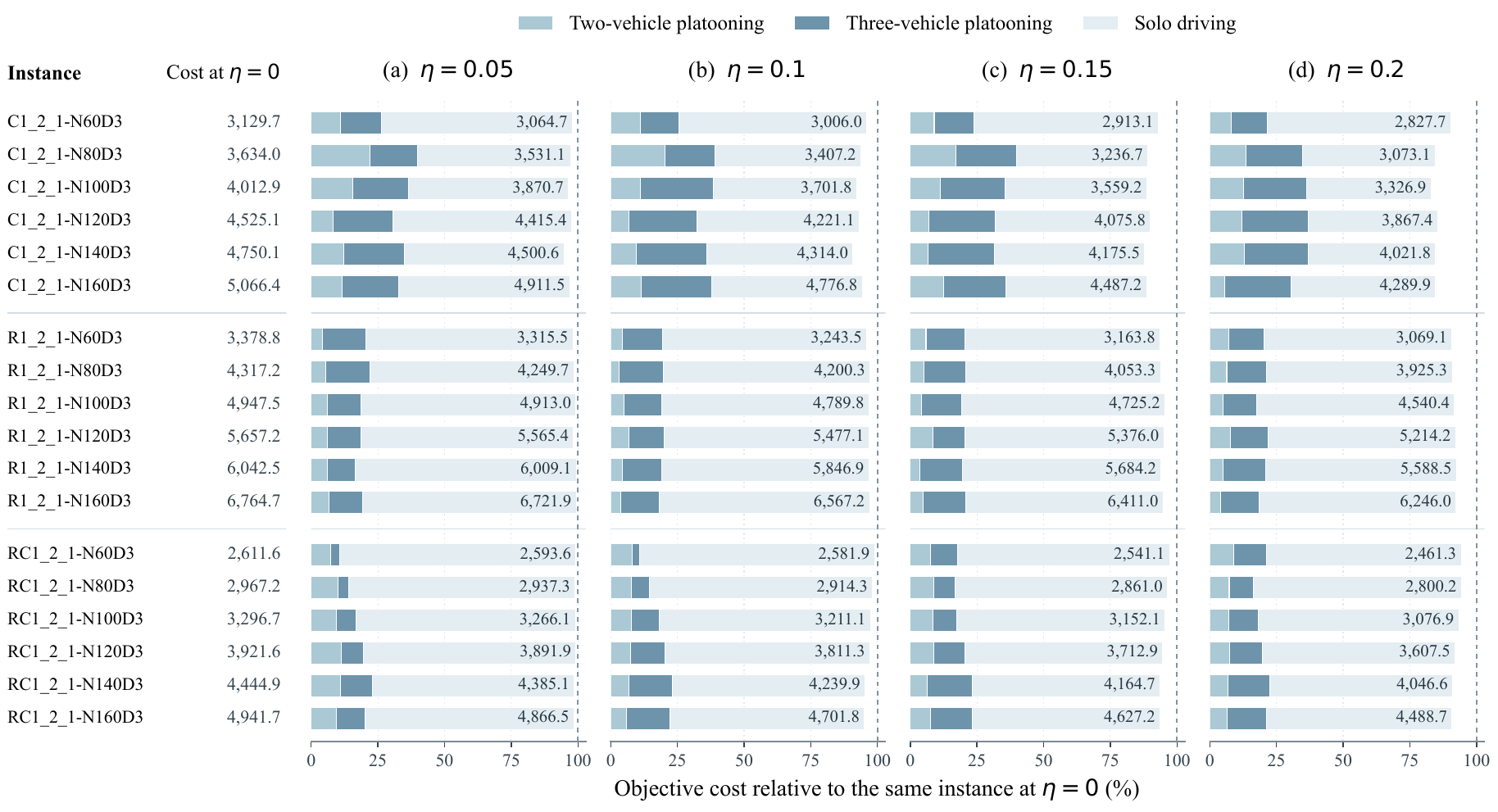}
\renewcommand{\figurename}{Figure}
\caption{Energy cost composition under different platooning saving coefficients.}
\label{platooning cost composition}
\end{figure}

\begin{figure}[pos=!htbp]
\centering
\includegraphics[width = 1.00\textwidth]{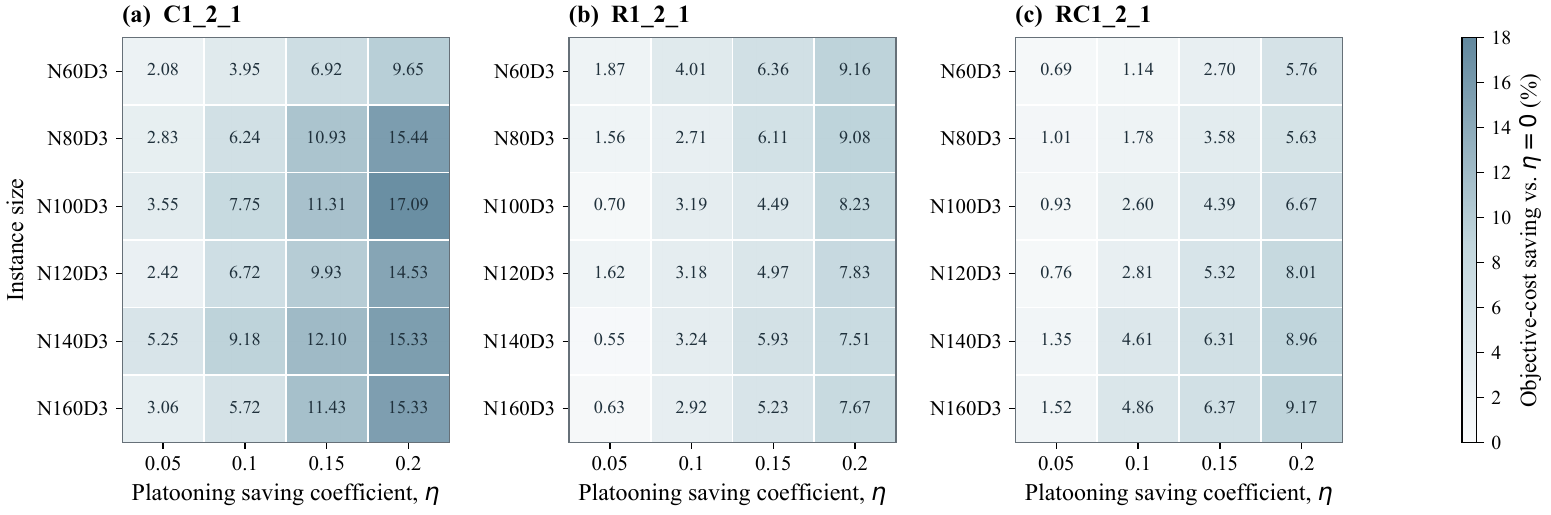}
\renewcommand{\figurename}{Figure}
\caption{Percentage reductions in energy costs relative to the solo-driving baseline ($\eta=0$, $L=1$) across instance types and customer scales.}
\label{platooning cost saving}
\end{figure}

To assess the impact of the platooning saving coefficient $\eta$ on total energy costs, we apply the proposed ALNS algorithm to C-, R-, and RC-type instances with customer sizes ranging from $N=60$ to $N=160$, considering $\eta\in\{0,0.05,0.1,0.15,0.2\}$. For the solo-driving baseline, we set $\eta=0$ to remove the energy discount and $L=1$ to disable platooning in the ALNS. For all positive values of $\eta$, we allow up to three vehicles per platoon ($L=3$). We report percentage reductions in total energy cost relative to the solo-driving baseline. Comparisons among positive values of $\eta$ show how total energy cost varies with the coefficient when platooning is allowed. The stacked bar chart in Figure~\ref{platooning cost composition} presents the contributions of solo driving, two-vehicle platooning, and three-vehicle platooning to total costs. As $\eta$ increases, total costs decrease, but solo driving continues to account for a considerable share, limiting the proportion of transportation costs that can benefit from platooning savings. The cost-saving heatmap in Figure~\ref{platooning cost saving} further reveals differences across spatial distributions. At $\eta=0.2$, C-type instances achieve cost reductions of 9.65\%--17.09\%, exceeding those of R-type instances (7.51\%--9.16\%) and RC-type instances (5.63\%--9.17\%). These results indicate greater relative cost-saving potential for clustered customer demand in the tested instances.

Platooning benefits also depend on the combined effects of customer spatial distribution and customer scale. As shown in Figure~\ref{platooning cost saving}, at $\eta=0.2$, the cost reduction for R-type instances generally decreases from 9.16\% at 60 customers to 7.67\% at 160 customers, whereas that for RC-type instances increases from 5.76\% to 9.17\%. The largest reduction among C-type instances occurs at 100 customers rather than at the largest scale. Thus, increasing the number of customers does not necessarily yield greater relative savings. From a modeling perspective, $\eta$ represents the assumed energy-saving efficiency of MV platooning, and a higher value reduces the energy cost of platooned travel. The greater benefits observed for C-type instances may be attributed to spatial clustering, which can facilitate shared travel segments and coordinated vehicle movements. From a managerial perspective, logistics enterprises serving clustered customer demand may obtain greater relative benefits from platooning. Therefore, when evaluating the value of using MVs, enterprises should consider both the vehicles' platooning energy-saving capabilities and the spatial characteristics of customer demand.

\FloatBarrier
\section{Conclusions}
\label{sec:Conclusions}
To address the problem of low efficiency in modern last-mile logistics, we investigate the variable platooning paradigm for modular autonomous vehicles. We formally define this as the modular autonomous vehicle variable platooning problem (MAVVPP), developing a mixed integer linear programming model to minimize the total energy cost considering multiple depots, time windows, and simultaneous pickup and delivery. Considering the strong coupling among routing decisions, dynamic platooning of vehicles, and time windows constraints, direct solution by commercial solvers becomes computationally challenging as the problem size increases. Accordingly, we design two efficient solution strategies. For small and medium-scale instances, an enhanced BD algorithm is proposed. By integrating problem-specific valid inequalities with the forward-backward time search, the enhanced BD tightens the master-problem relaxation and generates strengthened route-based feasibility cuts by identifying minimal time-infeasible subpaths. This substantially reduces redundant iterations and improves the computational scalability of the exact solution process. For large-scale instances, a platooning-enhanced ALNS algorithm is developed. This algorithm introduces tailored platoon-oriented destroy and repair operators, enabling a thorough exploration of the complex collaborative solution space of MVs. Extensive numerical experiments validate the effectiveness of the proposed model and algorithms. The enhanced BD algorithm obtains feasible solutions for all 84 tested small- and medium-scale instances and solves 70 to optimality, while the ALNS algorithm provides high-quality solutions with substantially lower computational times in the small- and medium-scale comparison and maintains good solution stability on the tested large-scale instances. Sensitivity analysis further reveals valuable managerial insights regarding modular vehicle platooning: The platooning strategy can effectively reduce the total energy cost, and the relative economic benefit is particularly pronounced in clustered (C-type) customer distribution networks within the tested instances. At $\eta=0.2$, the largest reduction in total energy cost relative to the solo-driving baseline is 17.09\%, observed on the C-type instance with 100 customers. However, increasing customer scale does not necessarily lead to greater relative savings. These results demonstrate the potential of modular vehicle fleets for reducing energy costs and highlight the importance of customer spatial characteristics when evaluating platooning benefits.

Although this study demonstrates the potential value of MVs in logistics networks, there is scope for future extensions. First, the current modeling framework does not consider the limitations imposed by battery capacity on the actual driving range of vehicles. In real-world operations, the travel distance of electric MVs is often strictly constrained by their real-time state of charge. Future research can incorporate accurate non-linear energy consumption models and charging constraints into the scheduling framework. Second, real-world urban logistics networks exhibit a high degree of uncertainty. Integrating stochastic customer demands or dynamic traffic conditions into the routing framework constitutes another important research direction, which can further enhance the robustness and real-time responsiveness of the multi-depot modular logistics system.

\section*{Acknowledgments}
This work is supported by the National Natural Science Foundation of China (Grant No. 72222021, 72431006, 72288101, W2411064), the Emerging Frontiers Cultivation Program of Tianjin University Interdisciplinary Center, and the Beijing-Tianjin-Hebei Basic Research Cooperation Project under Grant No. G2024210009.

\section*{Data availability}
Data will be made available on request.

\bibliographystyle{apalike}
\bibliography{cas-refs} 
\end{document}


\suppheading
\refstepcounter{table}\label{tab:acceleration-c}
{\large\bfseries Table \thetable.\enspace Performance of the four schemes for C-type instances.\par}
\vspace{5pt}
{\small
\renewcommand{\arraystretch}{1.12}
\setlength{\tabcolsep}{2pt}
\begin{tabular*}{\linewidth}{@{\extracolsep{\fill}}ll*{4}{rrr}@{}}
\toprule
Size & Instance & \multicolumn{3}{c}{Scheme 1} & \multicolumn{3}{c}{Scheme 2} & \multicolumn{3}{c}{Scheme 3} & \multicolumn{3}{c}{Scheme 4}\\
\cmidrule(lr){3-5}\cmidrule(lr){6-8}\cmidrule(lr){9-11}\cmidrule(lr){12-14}
& & UB & Time (s) & Gap (\%) & UB & Time (s) & Gap (\%) & UB & Time (s) & Gap (\%) & UB & Time (s) & Gap (\%)\\
\midrule

N10D1 & C101 & 288.0 & 0.7 & 0.0 & 288.0 & 0.4 & 0.0 & 288.0 & 25.6 & 0.0 & 288.0 & \besttime{0.3} & 0.0 \\
 & C102 & 312.0 & 1.9 & 0.0 & 312.0 & 1.3 & 0.0 & 312.0 & 1.8 & 0.0 & 312.0 & \besttime{0.6} & 0.0 \\
 & C201 & 247.0 & 0.9 & 0.0 & 247.0 & 0.4 & 0.0 & 247.0 & 29.1 & 0.0 & 247.0 & \besttime{0.2} & 0.0 \\
 & C202 & 250.0 & 0.8 & 0.0 & 250.0 & 0.7 & 0.0 & 250.0 & 106.8 & 0.0 & 250.0 & \besttime{0.6} & 0.0 \\
\addlinespace[2pt]
N15D1 & C101 & 326.0 & 2.2 & 0.0 & 326.0 & 1.6 & 0.0 & 326.0 & 1,611.1 & 0.0 & 326.0 & \besttime{1.2} & 0.0 \\
 & C102 & 386.2 & 4.1 & 0.0 & 386.2 & 2.7 & 0.0 & 386.2 & 48.7 & 0.0 & 386.2 & \besttime{0.9} & 0.0 \\
 & C201 & 349.0 & 29.4 & 0.0 & 349.0 & 5.0 & 0.0 & 349.0 & 320.4 & 0.0 & 349.0 & \besttime{2.4} & 0.0 \\
 & C202 & 341.0 & 24.2 & 0.0 & 341.0 & 7.0 & 0.0 & 341.0 & 932.5 & 0.0 & 341.0 & \besttime{3.8} & 0.0 \\
\addlinespace[2pt]
N20D2 & C101 & 490.0 & 26.8 & 0.0 & 490.0 & 24.2 & 0.0 & -- & \timelimit{7200.0} & -- & 490.0 & \besttime{6.5} & 0.0 \\
 & C102 & 466.6 & 38.9 & 0.0 & 466.6 & 38.9 & 0.0 & -- & \timelimit{7200.0} & -- & 466.6 & \besttime{9.6} & 0.0 \\
 & C201 & 397.0 & 49.1 & 0.0 & 397.0 & 39.0 & 0.0 & -- & \timelimit{7200.0} & -- & 397.0 & \besttime{13.3} & 0.0 \\
 & C202 & 373.0 & 112.8 & 0.0 & 373.0 & 129.2 & 0.0 & -- & \timelimit{7200.0} & -- & 373.0 & \besttime{29.8} & 0.0 \\
\addlinespace[2pt]
N25D2 & C101 & 550.0 & 478.9 & 0.0 & 550.0 & 228.0 & 0.0 & -- & \timelimit{7200.0} & -- & 550.0 & \besttime{5.4} & 0.0 \\
 & C102 & 598.0 & 29.6 & 0.0 & 598.0 & 57.6 & 0.0 & -- & \timelimit{7200.0} & -- & 598.0 & \besttime{7.5} & 0.0 \\
 & C201 & 465.0 & 361.9 & 0.0 & 465.0 & 90.5 & 0.0 & -- & \timelimit{7200.0} & -- & 465.0 & \besttime{35.1} & 0.0 \\
 & C202 & 501.0 & 283.6 & 0.0 & 501.0 & 292.5 & 0.0 & -- & \timelimit{7200.0} & -- & 501.0 & \besttime{45.3} & 0.0 \\
\addlinespace[2pt]
N30D2 & C101 & 647.4 & \timelimit{7200.0} & 6.3 & 647.4 & 1,320.8 & 0.0 & -- & \timelimit{7200.0} & -- & 647.4 & \besttime{20.6} & 0.0 \\
 & C102 & 602.0 & 76.4 & 0.0 & 602.0 & 120.6 & 0.0 & -- & \timelimit{7200.0} & -- & 602.0 & \besttime{7.9} & 0.0 \\
 & C201 & 544.2 & 1,393.7 & 0.0 & 544.2 & 357.8 & 0.0 & -- & \timelimit{7200.0} & -- & 544.2 & \besttime{68.5} & 0.0 \\
 & C202 & 527.0 & 2,798.4 & 0.0 & 527.0 & 1,393.8 & 0.0 & -- & \timelimit{7200.0} & -- & 527.0 & \besttime{113.2} & 0.0 \\
\addlinespace[2pt]
N35D3 & C101 & 660.0 & \timelimit{7200.0} & 6.9 & 660.0 & 5,204.2 & 0.0 & -- & \timelimit{7200.0} & -- & 660.0 & \besttime{484.7} & 0.0 \\
 & C102 & 645.0 & 396.8 & 0.0 & 645.0 & 787.1 & 0.0 & -- & \timelimit{7200.0} & -- & 645.0 & \besttime{51.3} & 0.0 \\
 & C201 & 626.6 & \timelimit{7200.0} & 7.3 & 626.2 & \timelimit{7200.0} & 8.1 & -- & \timelimit{7200.0} & -- & 626.2 & \besttime{1,217.6} & 0.0 \\
 & C202 & 617.0 & 2,852.7 & 0.0 & 617.0 & \timelimit{7200.0} & 5.3 & -- & \timelimit{7200.0} & -- & 617.0 & \besttime{783.5} & 0.0 \\
\addlinespace[2pt]
N40D3 & C101 & 674.0 & \timelimit{7200.0} & 17.1 & 674.0 & \timelimit{7200.0} & 2.3 & -- & \timelimit{7200.0} & -- & 674.0 & \besttime{852.4} & 0.0 \\
 & C102 & 705.0 & 2,572.5 & 0.0 & 705.0 & 1,725.3 & 0.0 & -- & \timelimit{7200.0} & -- & 705.0 & \besttime{403.1} & 0.0 \\
 & C201 & -- & \timelimit{7200.0} & -- & 658.8 & \timelimit{7200.0} & 12.7 & -- & \timelimit{7200.0} & -- & 658.8 & \besttime{3,805.9} & 0.0 \\
 & C202 & 668.6 & \timelimit{7200.0} & 8.5 & 678.6 & \timelimit{7200.0} & 14.6 & -- & \timelimit{7200.0} & -- & 668.6 & \besttime{2,345.4} & 0.0 \\
\bottomrule
\end{tabular*}\par}
\vspace{5pt}
{\footnotesize \schemekey\par}

{\footnotesize UB is the best feasible objective value. Gap is the final optimality gap. Bold indicates the shortest time among schemes proving optimality. A dagger ($\dagger$) denotes the 7200-s time limit. A dash denotes an unavailable value. These conventions apply to Tables S1--S3.\par}

\newpage
\suppheading
\refstepcounter{table}\label{tab:acceleration-r}
{\large\bfseries Table \thetable.\enspace Performance of the four schemes for R-type instances.\par}
\vspace{5pt}
{\small
\renewcommand{\arraystretch}{1.12}
\setlength{\tabcolsep}{2pt}
\begin{tabular*}{\linewidth}{@{\extracolsep{\fill}}ll*{4}{rrr}@{}}
\toprule
Size & Instance & \multicolumn{3}{c}{Scheme 1} & \multicolumn{3}{c}{Scheme 2} & \multicolumn{3}{c}{Scheme 3} & \multicolumn{3}{c}{Scheme 4}\\
\cmidrule(lr){3-5}\cmidrule(lr){6-8}\cmidrule(lr){9-11}\cmidrule(lr){12-14}
& & UB & Time (s) & Gap (\%) & UB & Time (s) & Gap (\%) & UB & Time (s) & Gap (\%) & UB & Time (s) & Gap (\%)\\
\midrule

N10D1 & R101 & 407.0 & 0.6 & 0.0 & 407.0 & 1.7 & 0.0 & 407.0 & 169.5 & 0.0 & 407.0 & \besttime{0.4} & 0.0 \\
 & R102 & 443.0 & 8.2 & 0.0 & 443.0 & 2.3 & 0.0 & 443.0 & 111.0 & 0.0 & 443.0 & \besttime{1.2} & 0.0 \\
 & R201 & 254.0 & 6.0 & 0.0 & 254.0 & 10.5 & 0.0 & 254.0 & 159.8 & 0.0 & 254.0 & \besttime{0.7} & 0.0 \\
 & R202 & 331.0 & 2.8 & 0.0 & 331.0 & 7.4 & 0.0 & 331.0 & 111.8 & 0.0 & 331.0 & \besttime{1.6} & 0.0 \\
\addlinespace[2pt]
N15D1 & R101 & 639.0 & 11.1 & 0.0 & 639.0 & 1.7 & 0.0 & 639.0 & 6779.4 & 0.0 & 639.0 & \besttime{0.8} & 0.0 \\
 & R102 & 563.8 & 137.6 & 0.0 & 563.8 & 13.1 & 0.0 & 563.8 & 6262.2 & 0.0 & 563.8 & \besttime{2.2} & 0.0 \\
 & R201 & 415.0 & 275.9 & 0.0 & 415.0 & 62.6 & 0.0 & 415.0 & 6649.0 & 0.0 & 415.0 & \besttime{19.5} & 0.0 \\
 & R202 & 435.0 & 2686.3 & 0.0 & 435.0 & 302.6 & 0.0 & 435.0 & \timelimit{7200.0} & 2.5 & 435.0 & \besttime{8.0} & 0.0 \\
\addlinespace[2pt]
N20D2 & R101 & 610.0 & 28.7 & 0.0 & 610.0 & 164.8 & 0.0 & -- & \timelimit{7200.0} & -- & 610.0 & \besttime{13.6} & 0.0 \\
 & R102 & 602.0 & 258.0 & 0.0 & 602.0 & 911.9 & 0.0 & -- & \timelimit{7200.0} & -- & 602.0 & \besttime{10.9} & 0.0 \\
 & R201 & 418.0 & \besttime{124.4} & 0.0 & 418.0 & 816.8 & 0.0 & -- & \timelimit{7200.0} & -- & 418.0 & 291.7 & 0.0 \\
 & R202 & 408.0 & 379.2 & 0.0 & 408.0 & 1,937.3 & 0.0 & -- & \timelimit{7200.0} & -- & 408.0 & \besttime{18.1} & 0.0 \\
\addlinespace[2pt]
N25D2 & R101 & 668.0 & 31.9 & 0.0 & 668.0 & 436.2 & 0.0 & -- & \timelimit{7200.0} & -- & 668.0 & \besttime{21.2} & 0.0 \\
 & R102 & 692.0 & 5872.7 & 0.0 & 692.0 & 994.9 & 0.0 & -- & \timelimit{7200.0} & -- & 692.0 & \besttime{20.2} & 0.0 \\
 & R201 & 486.0 & 3153.2 & 0.0 & 486.0 & 2362.4 & 0.0 & -- & \timelimit{7200.0} & -- & 486.0 & \besttime{74.9} & 0.0 \\
 & R202 & 492.0 & 6377.9 & 0.0 & 492.0 & 3365.4 & 0.0 & -- & \timelimit{7200.0} & -- & 492.0 & \besttime{68.5} & 0.0 \\
\addlinespace[2pt]
N30D2 & R101 & 770.2 & 74.7 & 0.0 & 770.2 & 566.4 & 0.0 & -- & \timelimit{7200.0} & -- & 770.2 & \besttime{37.5} & 0.0 \\
 & R102 & 836.0 & \timelimit{7200.0} & 2.8 & 836.0 & 2190.1 & 0.0 & -- & \timelimit{7200.0} & -- & 836.0 & \besttime{55.3} & 0.0 \\
 & R201 & 546.0 & \timelimit{7200.0} & 3.0 & 546.0 & \timelimit{7200.0} & 5.9 & -- & \timelimit{7200.0} & -- & 546.0 & \besttime{385.1} & 0.0 \\
 & R202 & 570.6 & \timelimit{7200.0} & 8.0 & 566.2 & \timelimit{7200.0} & 12.1 & -- & \timelimit{7200.0} & -- & 564.2 & \besttime{805.8} & 0.0 \\
\addlinespace[2pt]
N35D3 & R101 & 816.0 & 4343.3 & 0.0 & 816.0 & 3512.0 & 0.0 & -- & \timelimit{7200.0} & -- & 816.0 & \besttime{465.3} & 0.0 \\
 & R102 & 910.6 & \timelimit{7200.0} & 15.8 & 910.6 & \timelimit{7200.0} & 13.7 & -- & \timelimit{7200.0} & -- & 910.0 & \besttime{318.3} & 0.0 \\
 & R201 & 638.2 & \timelimit{7200.0} & 16.4 & 620.0 & \timelimit{7200.0} & 12.2 & -- & \timelimit{7200.0} & -- & 610.0 & \besttime{978.0} & 0.0 \\
 & R202 & 772.0 & \timelimit{7200.0} & 13.4 & 740.6 & \timelimit{7200.0} & 14.2 & -- & \timelimit{7200.0} & -- & 720.2 & \timelimit{7200.0} & 8.0 \\
\addlinespace[2pt]
N40D3 & R101 & 926.0 & \timelimit{7200.0} & 1.8 & 926.0 & 6409.0 & 0.0 & -- & \timelimit{7200.0} & -- & 926.0 & \besttime{3947.2} & 0.0 \\
 & R102 & -- & \timelimit{7200.0} & -- & -- & \timelimit{7200.0} & -- & -- & \timelimit{7200.0} & -- & 1028.8 & \besttime{3666.6} & 0.0 \\
 & R201 & -- & \timelimit{7200.0} & -- & -- & \timelimit{7200.0} & -- & -- & \timelimit{7200.0} & -- & 688.0 & \timelimit{7200.0} & 2.6 \\
 & R202 & -- & \timelimit{7200.0} & -- & 971.0 & \timelimit{7200.0} & 32.4 & -- & \timelimit{7200.0} & -- & 774.2 & \timelimit{7200.0} & 7.6 \\
\bottomrule
\end{tabular*}\par}
\vspace{5pt}
{\footnotesize \schemekey\par}

\newpage
\suppheading
\refstepcounter{table}\label{tab:acceleration-rc}
{\large\bfseries Table \thetable.\enspace Performance of the four schemes for RC-type instances.\par}
\vspace{5pt}
{\small
\renewcommand{\arraystretch}{1.12}
\setlength{\tabcolsep}{2pt}
\begin{tabular*}{\linewidth}{@{\extracolsep{\fill}}ll*{4}{rrr}@{}}
\toprule
Size & Instance & \multicolumn{3}{c}{Scheme 1} & \multicolumn{3}{c}{Scheme 2} & \multicolumn{3}{c}{Scheme 3} & \multicolumn{3}{c}{Scheme 4}\\
\cmidrule(lr){3-5}\cmidrule(lr){6-8}\cmidrule(lr){9-11}\cmidrule(lr){12-14}
& & UB & Time (s) & Gap (\%) & UB & Time (s) & Gap (\%) & UB & Time (s) & Gap (\%) & UB & Time (s) & Gap (\%)\\
\midrule

N10D1 & RC101 & 470.0 & 6.3 & 0.0 & 470.0 & \besttime{0.8} & 0.0 & 470.0 & 349.4 & 0.0 & 470.0 & 1.7 & 0.0 \\
 & RC102 & 529.8 & 148.0 & 0.0 & 529.8 & 18.5 & 0.0 & 529.8 & 4,611.6 & 0.0 & 529.8 & \besttime{11.6} & 0.0 \\
 & RC201 & 344.2 & 37.1 & 0.0 & 344.2 & 2.3 & 0.0 & 344.2 & 484.1 & 0.0 & 344.2 & \besttime{2.0} & 0.0 \\
 & RC202 & 305.0 & 16.2 & 0.0 & 305.0 & 4.6 & 0.0 & 305.0 & 162.7 & 0.0 & 305.0 & \besttime{1.9} & 0.0 \\
\addlinespace[2pt]
N15D1 & RC101 & 644.0 & 27.4 & 0.0 & 644.0 & 5.6 & 0.0 & -- & \timelimit{7200.0} & -- & 644.0 & \besttime{4.1} & 0.0 \\
 & RC102 & 686.2 & 2814.5 & 0.0 & 686.2 & \besttime{65.5} & 0.0 & -- & \timelimit{7200.0} & -- & 686.2 & 73.9 & 0.0 \\
 & RC201 & 475.4 & 2527.0 & 0.0 & 475.4 & 244.6 & 0.0 & -- & \timelimit{7200.0} & -- & 475.4 & \besttime{57.6} & 0.0 \\
 & RC202 & 432.0 & 634.5 & 0.0 & 432.0 & 37.8 & 0.0 & -- & \timelimit{7200.0} & -- & 432.0 & \besttime{8.2} & 0.0 \\
\addlinespace[2pt]
N20D2 & RC101 & 736.6 & 326.8 & 0.0 & 736.6 & 126.8 & 0.0 & -- & \timelimit{7200.0} & -- & 736.6 & \besttime{17.5} & 0.0 \\
 & RC102 & 729.8 & \timelimit{7200.0} & 15.8 & 720.0 & 2,385.1 & 0.0 & -- & \timelimit{7200.0} & -- & 720.0 & \besttime{1213.3} & 0.0 \\
 & RC201 & 549.2 & \timelimit{7200.0} & 15.5 & 537.6 & 2431.1 & 0.0 & -- & \timelimit{7200.0} & -- & 537.6 & \besttime{894.5} & 0.0 \\
 & RC202 & 586.8 & \timelimit{7200.0} & 8.4 & 586.8 & 2277.2 & 0.0 & -- & \timelimit{7200.0} & -- & 586.8 & \besttime{153.8} & 0.0 \\
\addlinespace[2pt]
N25D2 & RC101 & 870.0 & 5930.6 & 0.0 & 870.0 & 1661.3 & 0.0 & -- & \timelimit{7200.0} & -- & 870.0 & \besttime{348.2} & 0.0 \\
 & RC102 & 843.2 & \timelimit{7200.0} & 16.7 & 840.4 & 3762.0 & 0.0 & -- & \timelimit{7200.0} & -- & 840.4 & \besttime{1673.5} & 0.0 \\
 & RC201 & 588.0 & \timelimit{7200.0} & 11.4 & 574.8 & \timelimit{7200.0} & 6.4 & -- & \timelimit{7200.0} & -- & 574.8 & \besttime{6549.3} & 0.0 \\
 & RC202 & 678.2 & \timelimit{7200.0} & 10.0 & 663.0 & \timelimit{7200.0} & 4.5 & -- & \timelimit{7200.0} & -- & 663.0 & \besttime{230.1} & 0.0 \\
\addlinespace[2pt]
N30D2 & RC101 & 904.0 & \timelimit{7200.0} & 12.9 & 904.0 & 6579.9 & 0.0 & -- & \timelimit{7200.0} & -- & 904.0 & \besttime{3217.8} & 0.0 \\
 & RC102 & -- & \timelimit{7200.0} & -- & 971.8 & \timelimit{7200.0} & 20.3 & -- & \timelimit{7200.0} & -- & 948.4 & \timelimit{7200.0} & 15.1 \\
 & RC201 & 720.6 & \timelimit{7200.0} & 26.0 & 720.2 & \timelimit{7200.0} & 23.4 & -- & \timelimit{7200.0} & -- & 720.2 & \timelimit{7200.0} & 21.3 \\
 & RC202 & -- & \timelimit{7200.0} & -- & 762.2 & \timelimit{7200.0} & 17.6 & -- & \timelimit{7200.0} & -- & 743.0 & \timelimit{7200.0} & 5.6 \\
\addlinespace[2pt]
N35D3 & RC101 & -- & \timelimit{7200.0} & -- & 896.0 & \timelimit{7200.0} & 12.6 & -- & \timelimit{7200.0} & -- & 896.0 & \timelimit{7200.0} & 3.9 \\
 & RC102 & -- & \timelimit{7200.0} & -- & -- & \timelimit{7200.0} & -- & -- & \timelimit{7200.0} & -- & 934.0 & \timelimit{7200.0} & 19.1 \\
 & RC201 & -- & \timelimit{7200.0} & -- & -- & \timelimit{7200.0} & -- & -- & \timelimit{7200.0} & -- & 751.6 & \timelimit{7200.0} & 15.1 \\
 & RC202 & -- & \timelimit{7200.0} & -- & -- & \timelimit{7200.0} & -- & -- & \timelimit{7200.0} & -- & 971.4 & \timelimit{7200.0} & 25.7 \\
\addlinespace[2pt]
N40D3 & RC101 & -- & \timelimit{7200.0} & -- & -- & \timelimit{7200.0} & -- & -- & \timelimit{7200.0} & -- & 1025.6 & \timelimit{7200.0} & 11.9 \\
 & RC102 & -- & \timelimit{7200.0} & -- & -- & \timelimit{7200.0} & -- & -- & \timelimit{7200.0} & -- & 988.0 & \timelimit{7200.0} & 14.6 \\
 & RC201 & -- & \timelimit{7200.0} & -- & -- & \timelimit{7200.0} & -- & -- & \timelimit{7200.0} & -- & 921.0 & \timelimit{7200.0} & 16.8 \\
 & RC202 & -- & \timelimit{7200.0} & -- & -- & \timelimit{7200.0} & -- & -- & \timelimit{7200.0} & -- & 978.0 & \timelimit{7200.0} & 15.5 \\
\bottomrule
\end{tabular*}\par}
\vspace{5pt}
{\footnotesize \schemekey\par}